\documentclass[
reprint,
superscriptaddress,
showpacs,
nofootinbib,
amsmath,amssymb,
aps,
prl,
floatfix,longbibliography
]{revtex4-2}

\usepackage{graphicx}
\usepackage{dcolumn}
\usepackage{float}
\usepackage{booktabs}
\usepackage{mathtools}
\usepackage{bbm}
\usepackage{bm}
\usepackage{mathrsfs}
\usepackage{xcolor}
\usepackage{siunitx}
\usepackage{appendix}
\usepackage{makecell}
\usepackage{placeins}
\usepackage{array}

\usepackage[normalem]{ulem}

\usepackage[
hypertexnames=true,
breaklinks=true,
bookmarksnumbered=true,
bookmarksopen=true,
colorlinks=true,
linktocpage=true,
citecolor=blue,
urlcolor=magenta,
linkcolor=magenta
]{hyperref}

\definecolor{boundaryblue}{HTML}{0072B2}
\definecolor{boundaryorange}{HTML}{D55E00}
\definecolor{boundarygreen}{HTML}{009E73}
\definecolor{boundarypurple}{HTML}{8E5EA2}
\begin{document}
\title{Singular Localization in One-Dimensional Quasiperiodic Lattices}

\author{Wenzhi Wang}
\affiliation{Laboratory of Quantum Information, University of Science and Technology of China, Hefei 230026, China}
\affiliation{Hefei National Laboratory, University of Science and Technology of China, Hefei 230088, China}
\author{Wei Yi}
\email{wyiz@ustc.edu.cn}
\affiliation{Laboratory of Quantum Information, University of Science and Technology of China, Hefei 230026, China}
\affiliation{Anhui Province Key Laboratory of Quantum Network, University of Science and Technology of China, Hefei 230026, China}
\affiliation{CAS Center for Excellence in Quantum Information and Quantum Physics, Hefei 230026, China}
\affiliation{Hefei National Laboratory, University of Science and Technology of China, Hefei 230088, China}

\begin{abstract}
We report an unconventional type of localized states in a general class of one-dimensional quasiperiodic models with imaginary gauge potentials.
Therein, the eigen wave functions have finite support only on isolated lattice sites in the thermodynamic limit, without a decaying spatial profile near these localization centers.
Such a scenario, dubbed singular localization, exhibits features akin to subexponential localization or delocalization, despite their fundamental differences in origin and appearance.
Specifically, while the eigenstate localization is determined by the interference between the imaginary gauge potentials on different lattice sites, the singular-localization features
derive from the scaling behavior of the gauge potential close to their poles. 
We analytically characterize the singularly localized states with general examples, and construct an experimentally relevant model with rich mobility edges. 
Our study enriches the family of weakly localized states, and facilitates the engineering of
singularly polarized states based on general principles.
\end{abstract}

\maketitle

\textit{Introduction.---}
Under disorder, a particle's wave function can become exponentially localized, thus directly impacting the transport properties of the system~\cite{Anderson1958,Abrahams1979,Lee1985,Schwartz2007,Billy2008}. 
Such a paradigm, known as the Anderson localization, has served as the foundation and reference for  more exotic scenarios such as the critical localization~\cite{Kohmoto1987,Hiramoto1989,Evers2008,Xiao2021Critical,Goncalves2023}, or weaker localizations with wave functions decaying slower than exponential from the localization centers~\cite{Inui1994,Mirlin1996,Simonov2016,Saha2019,Longhi2025,Zhong2026,Gopalakrishnan2017,Monthus2019}. 
In these latter cases, quasiperiodic disorder often plays a key role, offering a weaker form of disorder and enabling localization-delocalization transitions~\cite{Aubry1980,Roati2008,Lahini2009,Biddle2010,Ganeshan2015,Luschen2018,Wang2020}.
In recent studies, the introduction of non-Hermiticity has led to the discovery of a variety of exotic localized states, such as asymmetric localization~\cite{Jiang2019,Li2024,Tong2025}, boundary-sensitive localization~\cite{Li2025,Wang2026},
and one-sided localization~\cite{Longhi2021}, 
which are underpinned by the interplay of quasiperiodicity with non-Hermitian spectral topology and non-Hermitian symmetries~\cite{Longhi2019,Liu2020,Liu2021,Weidemann2022}.
In all these cases, a localized state typically acquires a wave function with a decaying spatial profile, whether it be exponential, subexponential, or polynomial.

In this work, we report a new type of weakly localized states, whose wave functions are confined to isolated localization centers in the thermodynamic limit, with no surrounding decaying spatial profiles.
Dubbed the singular localization, these states are eigenstates of a general class of one-dimensional quasiperiodic lattice models with imaginary gauge potentials~\cite{Hatano1996,Dong2026}. 
While the interference between gauge potentials on different sites directly relate the eigenstates' wave functions with the gauge potential, scaling behavior of the potential close to its poles determines the singularly localized features. 
Specifically, these states exhibit vanishing fractal dimension and Lyapanov exponent (LE) in the thermodynamic limit, reflecting their weak-localization nature, despite the apparent sharp peaks at the localization centers.
We then construct an experimentally accessible three-band tight-binding model which is connected to the general model following a Feshbach projection~\cite{Feshbach1958,Jiang2023Mosaic,
Eek2024,Hu2025Network,He2026Network}.
As a result, the constructed model possesses rich mobility edges separating the exponentially localized and extended states, as well as regions with singularly localized states.

\textit{Singular localization.---}
We consider a general one-dimensional quasiperiodic model with non-reciprocal hopping rates
\begin{equation}
 H=\sum_{n=1}^{L}
 \left(e^{h_n}|n+1\rangle\langle n|
       +e^{-h_n}|n\rangle\langle n+1|\right),
 \label{eq:ring-H}
\end{equation}
where $n$ is the site label, $L$ the lattice size, and $h_n\in\mathbb{R}$ can be identified as the strength of an imaginary gauge potential. 
Under the periodic boundary condition, Hamiltonian (\ref{eq:ring-H}) can be analytically diagonalized following        
an imaginary gauge transformation $U=\sum_n e^{\sum_{j=1}^{n-1}h_j}|n\rangle\langle n|$, to get
\begin{align}
 \psi_{k,n}
 &\propto\exp\!\left(\sum_{j=1}^{n-1}h_j-\frac{n-1}{L}S_L\right)
 e^{iq_k(n-1)},\label{eq:ring-states}\\
 E_k&=2\cos(q_k+iS_L/L),\label{eq:E-k}
\end{align}
where $\psi_{k,n}$ is the support on site $n$ of the $k$th right eigenstate, $E_k$ is the corresponding eigenvalue, the quasimomenta $q_k=2\pi k/L$ for $k=0,\cdots,L-1$, 
and $S_L=\sum_{n=1}^{L}h_n$. 
Notably, the amplitudes of the Bloch waves in Eq.~(\ref{eq:ring-states}) are independent of $k$, meaning that all eigenstates share the same spatial profile.

For our purpose, we construct the gauge potential $h_n=\ln[f(x_n+\alpha)/f(x_n)]$ using a real non-negative periodic function $f(x)$, with 
$f(x+1)=f(x)$ and $x_n=\theta+(n-1)\alpha$. Here $\alpha=(\sqrt5-1)/2$, and $\theta$ is a real parameter. 
Due to the interference between gauge potentials on different sites, the spatial profile of all eigenstates is then governed by $f(x_n)$ and an exponential envelope $e^{-(n-1)S_L/L}$, with
\begin{equation}
\psi_{k,n}\propto f(x_n)e^{-(n-1)S_L/L}e^{iq_k(n-1)}.\label{eq:ring-states-f}
\end{equation}
The key finding of our work is that, for a general class of $f(x)$,
these eigenstates can be singularly localized.

Let us first illustrate our case with an example
\begin{equation}
 f(x)=\left|\frac{\sin[\pi(x+\beta_1)]}{\sin[\pi(x+\beta_0)]}\right|,
 \label{eq:sine-profile}
\end{equation}
where $\beta_0+\beta_1\equiv-\alpha\pmod1$, and $\cos(2\pi\beta_0)\ne\cos(2\pi\beta_1)$. 
It follows that 
\begin{align}
 h(x)=\ln\left|\frac{\cos(2\pi\beta_0)-\cos(2\pi x)}{\cos(2\pi\beta_1)-\cos(2\pi x)}\right|.
 \label{eq:two-log}
\end{align}
In each period, $f(x)$ has a pole at $p\pmod1=-\beta_0$, and a zero at $z\pmod1=-\beta_1$. 
In the vicinity of these points, we have the scaling relations $f(x)\propto d(x,p)^{-\kappa_p}$ with $\kappa_p=1$, and $f(x)\propto d(x,z)^{\tau_z}$ with $\tau_z=1$, respectively. Here  $d(x,y):=\min_{k\in\mathbb Z}|x-y-k|$ is the minimum decimal distance between $x$ and $y$. 

For the hopping rates to be well defined, we assume that none of $x_n$ falls on the pole or zero, but each approaches them at most as fast as $[\min_{n}d(x_n,p)]^{-1}=O(L^\Lambda)$ or $[\min_{n}d(x_n,z)]^{-1}=O(L^\Lambda)$, with \mbox{$\Lambda>1$}. This can be achieved by an appropriate choice of \mbox{$\theta$} in the expression of \mbox{$x_n$}.
As a result, we have $|S_L|/L=O(\ln L/L)$~\cite{supp}, which, according to Eq.~(\ref{eq:ring-states-f}), suggests that the spatial localization property of the eigenstates
are fully encoded in $f(x_n)$ in the thermodynamic limit ($L\to +\infty$).

\begin{figure}[tbp]
 \centering
 \includegraphics[width=\columnwidth]{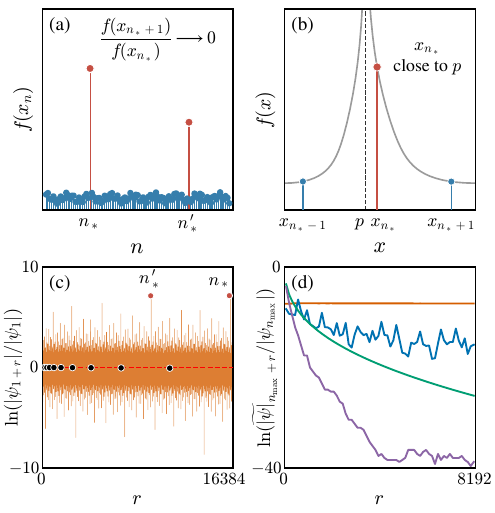}
 \caption{(a) Schematic illustration of the spatial profile of $f(x_n)$, which captures the typical spatial distribution of a singularly localized state.
 Red dots indicate the localization peaks, with $n_\ast$ the site closest to the pole (see main text). Secondary peaks emerge at sites such as $n'_{\ast}$, where $d(x_{n'_\ast},p)$ is of the same order as $d(x_{n_\ast},p)$. 
 (b) Sketch of the function $f(x)$ in Eq.~\eqref{eq:sine-profile} near its single pole at $p$.
 Red and blue dots indicate $f(x_{n_*})$ and $f(x_{n_*\pm1})$, respectively, where $x_{n_*}$ is closest to $p$.
 (c) Relative wave-function profile of a singularly localized state given by Eq.~\eqref{eq:ring-states-f}. Red dots mark $n_\ast$ and $n'_\ast$, which are the closest and second closest to $p$, respectively. Black dots indicate values at Fibonacci separations $r=F_j$, and the red dashed line denotes $|\psi_{1+r}|=|\psi_1|$.
 (d) Median amplitude at distance $r$ from the highest peak $n_{\max}$.
 Orange, blue, green, and purple curves respectively correspond to our model, the Aubry-Andr\'e-Harper model with long-range hopping, a model with oscillating potentials, and a random gauge model (see Supplemental Material~\cite{supp} for details).
We set $|\psi_{n_{\max}}|=1$ and take the median $\widetilde{|\psi|}_{n_{\max}+r}$ over 128 consecutive sites and, for the random gauge model, over 128 realizations.
 For all calculations, we take $\beta_0=1/6$, $\beta_1=5/6-\alpha$, and $\theta=0.173$ for our model, and $L=2^{14}$.}
 \label{fig1}
\end{figure}

For the localization properties of $f(x_n)$, we now focus on its scaling behavior near the pole. 
Since $\kappa_p>1/2$, we have the inequality~\cite{supp}
\begin{equation}
 \sum_{n=1}^{L}{[f(x_n)]}^2\le C\max_{1\le n\le L}{[f(x_n)]}^2,
 \label{eq:ampbound}
\end{equation}
where $C$ is a constant. 
It follows that the participation ratio $K_2$ is also bounded, so that the fractal dimension $D_2$ tends to zero in the thermodynamic limit
\begin{align}
 K_2&=\frac{\bigl(\sum_{n=1}^{L}{[f(x_n)]}^2\bigr)^2}
                   {\sum_{n=1}^{L}{[f(x_n)]}^4}\le C^2,  \label{eq:participation}\\
 D_2&=\frac{\ln K_2(L)}{\ln L}\longrightarrow0.
 \label{eq:D2}
\end{align}
These suggest that the eigenstates are all localized. 

But the localization is singular and without a spatial profile.
To demonstrate this, we consider the site $n_\ast$ closest to the pole, where 
its $d(x_{n_*},p)$ is the smallest among all sites.
According to the three-gap theorem~\cite{vanRavenstein1988,Goda2024}, we have $d(x_{n_*},p)=O(L^{-1})$, such that $f(x_{n_*})$ is at least of the order $L^{\kappa_p}$ in the thermodynamic limit~\cite{supp}. 
Furthermore, for $x_{n_*\pm1}$, we have $d(x_{n_*\pm1},p)=(1-\alpha)+O(L^{-1})$, 
meaning that $x_{n_*\pm1}$ are well separated from $p$ (modulo $1$), with 
$f(x_{n_*\pm1})=O(1)$. 
It is then straightforward to show
\begin{equation}
 \frac{f(x_{n_*})}{\max\{f(x_{n_*-1}),f(x_{n_*+1})\}}\ge cL^{\kappa_p},
 \label{eq:nonenvelope}
\end{equation}
with the $L$-independent parameter $c>0$. 
Since this ratio diverges in the thermodynamic limit, we expect a strong localization peak at $n_*$, with vanishingly small population in its vicinity, but without a gradual decay over the adjacent sites. 
This is schematically illustrated in Fig.~\ref{fig1}(a)(b), where the landscape of isolated sharp peaks against a suppressed background appear distinct from those of previously studied localized states with decaying spatial profiles.
Note that localization peaks observed at $n_\ast$ also
occur at sites such as $n'_\ast$ in
Fig.~\ref{fig1}(a), where $d(x_{n'_\ast},p)$
is of the same order as $d(x_{n_\ast},p)$~\cite{supp}.

For further characterization of the singular localization, we calculate the Lyapunov exponent (LE)~\cite{Wang2026,Huckestein1995} 
\begin{equation}
 \gamma_f(E)=\min_{i=1,2}|\ell_i^{(f)}(E)|,
 \label{eq:f-LE-main}
\end{equation}
where
\begin{equation}
 \ell_i^{(f)}(E)=\lim_{L\to\infty}
 \frac{\ln\sigma_i\!\left(M_L^{(f)}\cdots M_1^{(f)}\right)}{L}.
 \label{eq:f-transfer-exponents-main}
\end{equation}
Here $\sigma_i$ ($i=1,2$) are the singular values of the matrix product $M_L^{(f)}\cdots M_1^{(f)}$, and $M_n^{(f)}$ are the transfer matrices of Eq.~\eqref{eq:ring-H} given by
\begin{equation}
 M_n^{(f)}(E)=
 \begin{pmatrix}
 \dfrac{E f(x_{n+1})}{f(x_n)}&-\dfrac{f(x_{n+1})}{f(x_{n-1})}\\[3pt]
 1&0
 \end{pmatrix}.
 \label{eq:f-transfer-main}
\end{equation}

Under the aforementioned conditions $[\min_{n}d(x_n,p)]^{-1}=O(L^\Lambda)$ and $[\min_{n}d(x_n,z)]^{-1}=O(L^\Lambda)$, the LE $\gamma_f(E_k)$ vanishes in the thermodynamic limit for all $k$~\cite{supp}. Hence, while a vanishing LE (as $L\to\infty$) is generally associated with
weaker localization or even delocalization, 
singularly localized states also exhibit vanishing LEs. 
These are in contrast to the positive LEs characteristic of the conventional Anderson localization.

On the other hand, the absence of a global decay for singularly localized states is  
captured by the amplitude return at Fibonacci separations~\cite{Ketoja1995,Satija2013}. Denoting $F_j$ as the $j$th Fibonacci number with $F_0=0$ and $F_1=1$, we have $x_{n+F_j}\to x_n\pmod{1}$ for $j\to +\infty$, since $F_j\alpha$ approaches an integer in the same limit.
Hence, for a site $n$ sufficiently far away from the pole and zero, that is, when both $d(x_n,p)$ and $d(x_n,z)$ remain nonzero in the thermodynamic limit, we have
$f(x_{n+F_j})/f(x_n)\to 1$ as $j \to +\infty$, meaning that the wave-function amplitude should return to its original value over sufficiently large Fibonacci separations.

Figure~\ref{fig1}(c) illustrates the typical spatial profile of an eigenstate wave function (relative to site $n=1$, which is far away from the pole and zero). 
While the local peaks are sharp against the amplitudes of the nearby sites, a global spatial envelope is absent. 
This is in contrast to previously studied examples of subexponential localizations [see comparison in Fig.~\ref{fig1}(d)].
Nevertheless, the relative amplitudes at Fibonacci separations [marked by dots in Fig.~\ref{fig1}(c)] are of the order unity, signaling the amplitude returns discussed above.
Notably, in a model with random imaginary gauge potentials, an amplitude return of order unity also arises~\cite{Longhi2025}, as an unbiased random walk should return to its starting position.
However, when measured from the largest peak, the eigenstates therein still feature a decaying spatial profile with $\sim e^{-C\sqrt r}$ for $1\ll r\ll L$ [see Fig.~\ref{fig1}(d) the purple curve].

\textit{Generalizations.---}
Our single-pole example in Eq.~(\ref{eq:sine-profile}) can be extended to cases with multiple poles, leading to singular localizations in more general forms. For instance, one may construct
\begin{equation}
  f(x)=
 \begin{cases}
  \displaystyle\prod_{j=0}^{m-1}v(x+j\alpha),&m\geq 1,\\[3pt]
  \displaystyle\prod_{j=m}^{-1}\frac{1}{v(x+j\alpha)},&m\leq -1,
 \end{cases}
 \label{eq:fm}
\end{equation}
with $v(x)=\left|\sin[\pi(x-\beta_1)]/\sin[\pi(x-\beta_0)]\right|$, $\beta_0+\beta_1\equiv m\alpha\pmod1$ and $\cos(2\pi\beta_0)\ne\cos(2\pi\beta_1)$. 
It follows that $h_n=\ln[f(x_n+\alpha)/f(x_n)]$ has the same form as that of Eq.~\eqref{eq:two-log}. However, for a given nonzero integer $m$, there are altogether $|m|$ poles in Eq.~(\ref{eq:fm}), at $p_j=\beta_0-\alpha j$ with $j=0,\ldots,m-1$ for $m\geq 1$, and at $p_j=\beta_1+j\alpha$ with $j=1,\ldots,|m|$ for $m\leq -1$.
As a result, the eigenstates are localized on $|m|$ consecutive sites. 
More concretely, for $m\geq 1$, if $x_{n_*}$ is the closest to
$\beta_0$, then $x_{n_*-j}$ is equally close to the pole
$\beta_0-j\alpha$ (with $j=0,\ldots,m-1$).
Likewise, for $m\leq -1$, if $x_{n_*}$ is the closest to $\beta_1+\alpha$,
then $x_{n_*+j}$ is equally close to the pole
$\beta_1+(j+1)\alpha$ (with $j=0,\ldots,|m|-1$). 
As other sites can be considered well separated from the poles, their populations 
vanish in the thermodynamic limit.

More generally, singular localization arises for any choice of real and
non-negative periodic function $f(x)$ with the following conditions~\cite{supp}: i) it has finitely many poles and zeros, among which there exists at least one pole; ii) near any given pole $p$,  $f(x)\propto d(x,p)^{-\kappa_p}$ with $\kappa_p>1/2$; iii) near any given zero $z$, $f(x)\propto d(x,z)^{\tau_z}$ with $\tau_z>0$. Properties of the singularly localized states are similar to the examples discussed above.

\textit{An experimentally relevant model.---}
Though the conditions for the singular localization appear complicated, they can be engineered 
in experimentally relevant sublattice models with pseudoperiodic hoppings. These models can be connected with Hamiltonian (\ref{eq:ring-H}) through the standard Feshbach projection. As a result of this connection, rich mobility edges typically arise between eigenstates with different localization properties.
 
We consider the following tight-binding model with three sites per unit cell
\begin{equation}
 \begin{aligned}
 H=\sum_{n=1}^{L}\bigl[&a_{n+1}^{\dagger}a_n+a_n^{\dagger}a_{n+1}
       +b_n^{\dagger}a_n+a_{n+1}^{\dagger}b_n\\
       &+c_n^{\dagger}a_{n+1}-a_n^{\dagger}c_n
       +(q_n+1)b_n^{\dagger}b_n+q_nc_n^{\dagger}c_n\bigr],
 \end{aligned}
 \label{eq:three-H}
\end{equation}
where $a_n(a_n^\dagger)$, $b_n(b_n^\dagger)$, and $c_n(c_n^\dagger)$ are the annihilation operators on sublattice sites $A$, $B$, and $C$, respectively, and $q_n=V\cos(2\pi x_n)$ with $x_n=\theta+(n-1)\alpha$.
Hamiltonian (\ref{eq:three-H}) is accessible to a wide range of experimental platforms such as photons, coupled wave guides, and cold atoms, where the sublattice sites and their couplings can be engineered through the manipulation of synthetic dimensions~\cite{Yu2025Synthetic,Lustig2019,Wang2021Frequency,Wang2021Braiding,Liang2022,Li2022Caging}.

Projecting out the components on sites $B$ and $C$, the eigen equation under the periodic boundary condition becomes
\begin{align}
 E\psi^a_n=r_{n-1}(E)\psi^a_{n-1}+r_n(E)^{-1}\psi^a_{n+1},
 \label{eq:reduced}
\end{align}
where $r_n(E)=(E-q_n)/(E-q_n-1)$, and $\psi^{a,b,c}_n$ are respectively the supports of the right eigenstate on sites $A$, $B$, $C$ of unit cell $n$, with $\psi^\mu_{n+L}=\psi^\mu_n$ ($\mu=a,b,c$).
Similar to the definition of $h_n$ from Eq.~(\ref{eq:ring-H}), we read off the 
logarithm of the effective hopping rate from Eq.~(\ref{eq:reduced}), which gives
\begin{align}
 h_E(x)&=\ln\left|\frac{E-V\cos(2\pi x)}{E-1-V\cos(2\pi x)}\right|,\\
 S_L(E)&=\sum_{j=1}^{L}h_E(x_j).
 \label{eq:energy-h}
\end{align}
Recalling the form of $h_n$ in Eq.~\eqref{eq:two-log}, we have
\begin{align}
 \beta_0(E)&=\frac{\arccos(E/V)}{2\pi}, \label{eq:beta0}\\
 \beta_1(E)&=\frac{\arccos[(E-1)/V]}{2\pi}.
 \label{eq:beta1}
\end{align}
By further considering the condition $\beta_0(E_m)+\beta_1(E_m)\equiv m\alpha\pmod1$, 
we derive analytically the eigenenergies at which singular localization should arise~\cite{supp}
\begin{equation}
 E_m=\frac12+\cot(\pi s_m)
       \sqrt{V^2\sin^2(\pi s_m)-\frac14},
 \label{eq:resonance-energy}
\end{equation}
where $s_m=m\alpha-\lfloor m\alpha\rfloor$,
with $2V\sin^2(\pi s_m)>1$.
Since $\beta_0(E)+\beta_1(E)$ is continuous and
strictly decreasing in $E$, eigenenergies for singular localization are countable
but dense in the range $(1-V,V)$ for $V\geq 0.5$.

For a better understanding of the spectral dependence of localization, we rearrange Eq.~(\ref{eq:reduced}) into
\begin{align}
\psi^a_{n+1}=z^{-1}r_n\psi^a_n,
  \label{eq:pbc-solution}
\end{align}
where $E=z+z^{-1}$ and $z^L=\prod_{j=1}^{L}r_j(E)$.  
Its dual can be obtained by a Fourier transform
$\psi_n^a=e^{i(n-1)\vartheta_0}
 \sum_{j\in\mathbb{Z}}u_j e^{2\pi i jx_n}$, leading to
\begin{align}
 (Eg_j-e^{i\vartheta_j})u_j
 =\frac V2(g_{j+1}u_{j+1}+g_{j-1}u_{j-1}),
 \label{eq:dual-main}
\end{align}
where $g_j=e^{i\vartheta_j}-z^{-1}$, 
and $\vartheta_j=\vartheta_0+2\pi j\alpha$. 
The transfer matrices of Eqs.~(\ref{eq:pbc-solution}) and (\ref{eq:dual-main}) are respectively
\begin{align}
 M_n(E;z)&=z^{-1}r_n(E),\label{eq:scalar-transfer-main}\\
 \widetilde M_j(E;z)&=
 \begin{pmatrix}
 \dfrac{2(Eg_j-e^{i\vartheta_j})}{Vg_{j+1}}
 &-\dfrac{g_{j-1}}{g_{j+1}}\\[3pt]
 1&0
 \end{pmatrix}.
 \label{eq:transfer-main}
\end{align}
And their respective LEs $\gamma(E)$ and $\widetilde\gamma(E)$ can be calculated following 
the definitions in Eq.~(\ref{eq:f-LE-main}).
The signs of LEs of the model and its dual characterize the eigenstate localization. 
Since exponentially localized states
generally have extended counterparts in the dual model,
$(\gamma,\widetilde\gamma)=(+,0)$ and $(0,+)$ correspond
to exponentially localized and extended states,
respectively~\cite{LiuXia2024,Li2026}.
While the combination $(\gamma,\widetilde\gamma)=(0,0)$ is usually regarded
as a signature of critical localization~\cite{LiuXianlong2026}, it can also correspond to 
singularly localized states, whose dual are extended.

\begin{figure}[tbp]
 \includegraphics[width=\columnwidth]{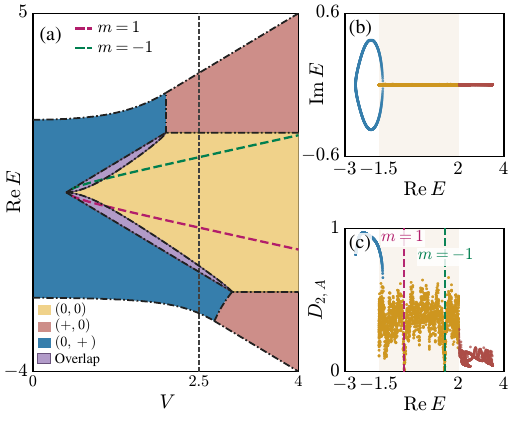}
 \caption{(a) Localization phase diagram of Hamiltonian \eqref{eq:three-H}.
 The blue, red, and yellow regions correspond to $(\gamma,\widetilde\gamma)=(0,+)$, $(+,0)$, and $(0,0)$, respectively.
 The purple region indicates an overlap of the blue and yellow regions in the projection of eigenenergies onto the real axis.
 The black dash-dotted lines indicate the analytical phase boundaries. 
 (b) Eigenspectrum in the complex plane, and (c) fractal dimension $D_{2,A}$ of the $A$ component,  both calculated at $V=2.5$.
 The eigenspectrum is colored consistently with the phase diagram in (a). 
 The shaded regions in (b)(c) correspond to $-1.5<\operatorname{Re}E<2$, marking the onset of the singularly localized states at the left boundary, and the exponentially localized to the right, respectively.
 The magenta and green dashed lines in (a)(c) indicate $E_{m=1}$ and $E_{m=-1}$, respectively.
 We take $L=2048$ and $\theta=0.173$ in (b)(c).}
 \label{fig2}
\end{figure}

\begin{figure}[tbp]
\centering
 \includegraphics[width=\columnwidth]{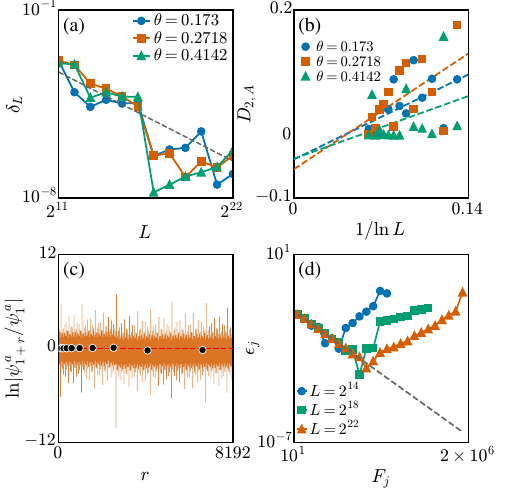}
 \caption{(a) Energy difference $\delta_L=|E_{m=-1,L}-E_{m=-1}|$ as a function of $L$, where $E_{m=-1,L}$ is the eigenenergy closest to $E_{m=-1}$. The gray dashed line indicates the $1/L$ scaling.
 (b) Fractal dimension $D_{2,A}$ of the corresponding eigenstate on sublattice $A$ as a function of $1/\ln L$. Dashed lines denote linear fits.
 (c) Spatial distribution of $|\psi^a_n|$ relative to $|\psi^a_1|$ for $L=2^{14}$. Black dots indicate the values at $r=F_j$, and the red dashed line indicates $|\psi^a_{1+r}|=|\psi^a_1|$.
 (d) Error in the amplitude returns $\epsilon_j=\bigl|\ln(|\psi^a_{1+F_j}|/|\psi^a_1|)\bigr|$ for $L=2^{14}$ (blue circles), $2^{18}$ (green squares), and $2^{22}$ (orange triangles), respectively.
The gray dashed line shows the limiting value of $\epsilon_j$ as $L\to\infty$ for each $F_j$,
which vanishes as $F_j\to\infty$.
Calculations in (b)(c)(d) are performed with the eigenstate at $E_{m=-1,L}$. 
 We take $\theta=0.173$ in (c)(d), and $V=2.5$ for all calculations.
 }
 \label{fig3}
\end{figure}

Figure~\ref{fig2}(a) shows how different spectral branches, distinguished by $(\gamma,\tilde{\gamma})$, evolve with $V$. 
While the eigenstates are all extended (blue) at small $V$, the localization phase diagram becomes richer at larger $V$, with multiple mobility edges separating different regions. Take the eigenstates at $V=2.5$ for instance. Depending on the eigenenergies [see Fig.~\ref{fig2}(b)], 
three different regions exist. The red region corresponds to the exponential localization, with large real eigenergies. The blue region indicates extended states, with complex eigenenergies. The yellow region in the interim, spanning $(-V,V)\cap(1-V,1+V)\cap(-2,2)$, features real eigenenergies, and plays host to the singularly localized states. In particular, we show $E_{m=\pm 1}$ with dashed lines, along which all eigenstates are singularly localized.  
The purple region indicates a mixture of extended eigenstates with complex eigenergies, together with singularly localized states of real eigenenegies.
The boundaries between different regions (dash-dotted lines) can be determined analytically from LEs~\cite{supp}.
We confirm the analyses above using the fractal-dimension calculations in Fig.~\ref{fig2}(c).

\textit{Finite-size effect.---}
Though a given $E_m$ may not be an eigenenergy for a finite-size system, as the system size $L$ increases, the eigenstate with the closest eigenenergy to $E_m$ asymptotically approaches the singularly localization state, acquiring its key features.

First, in a system with $L$ unit cells and for any given $E_m$, one can show that $\delta_L:=|E_{m,L}-E_m|\leq L^{-1+o(1)}$~\cite{supp}, where $E_{m,L}$ is the eigenenergy of the system that lies closest to $E_m$. This is numerically illustrated in Fig.~\ref{fig3}(a), where, regardless of $\theta$, we have $\left|E_{m=-1,L}-E_{m=-1}\right|\sim L^{-1}$ as $L\to \infty$.

Second, the eigenstate corresponding to $E_{m,L}$ also becomes more and more singularly localized in the thermodynamic limit. As illustrated in Fig.~\ref{fig3}(b), the fractal dimension of the state asymptotically vanishes as $L\to \infty$, indicating localization. 
On the other hand, singular localization can be reflected in the amplitude returns at Fibonacci separations.  
Figure~\ref{fig3}(c) shows these returns for the eigenstate at $E_{-1,L}$.

Due to the finite-size effect, the amplitude return typically becomes worse for larger Fibonacci separations $F_j$ in a given system, as shown in Fig.~\ref{fig3}(d). 
However, at any given $F_j$, the error in the amplitude return should approach the limiting case (gray-dashed line) for a sufficiently large system size.
Hence, it is reasonable to expect the preparation and detection of such exotic localization in an experimentally accessible finite-size system, without fine-tuning the parameters.s
In particular, owing to the dense distribution of $E_m$, 
singularly localized states should emerge in the
vicinity of any eigenenergy of a sufficiently large system within the appropriate parameter regime [yellow region in Fig.~\ref{fig2}(a) for instance].

\textit{Discussion.---}
We have revealed a new type of singularly localized states in one-dimensional pseudoperiodic systems, where isolated on-site localized peaks are surrounded by vanishingly small population of adjacent sites in the thermodynamic limit. 
As a result, the localization exhibits sharp peaks but no decaying spatial profile. 
While our discussion focuses on a non-Hermitian quasiperiodic model, we expect similar principles should apply to Hermitian quasiperiodic lattices, where appropriately designed poles in the hopping coefficients should also lead to singular localization.

\begin{acknowledgments}
This work is supported by the National Natural Science Foundation of China (Grant No. 12374479), and the Quantum Science and Technology-National Science and Technology Major Project (Grant No. 2021ZD0301205).
\end{acknowledgments}

\clearpage
\onecolumngrid
\hypersetup{linkcolor=blue,urlcolor=blue}
\setcounter{section}{0}
\setcounter{equation}{0}
\setcounter{figure}{0}
\setcounter{table}{0}
\renewcommand{\theHequation}{SM.\arabic{equation}}
\renewcommand{\theHfigure}{SM.\arabic{figure}}
\renewcommand{\theHtable}{SM.\arabic{table}}
\renewcommand{\theHsection}{SM.\arabic{section}}
\renewcommand{\thesection}{S\arabic{section}}
\renewcommand{\theequation}{S\arabic{equation}}
\renewcommand{\thefigure}{S\arabic{figure}}
\renewcommand{\thetable}{S\arabic{table}}
\setcounter{secnumdepth}{2}

\pdfbookmark[0]{Supplemental Material}{supplement}
\begin{center}
{\large\bfseries Supplemental Material for ``Singular Localization in One-Dimensional Quasiperiodic Lattices''\par}
\end{center}
\medskip

In this Supplemental Material, we derive the periodic eigenstates of the Hamiltonian in Eq.~(1) of the main text and discuss their localization properties (Secs.~\ref{sec:phase}--\ref{sec:LEs}). Section~\ref{sec:comparison} presents the models in Fig.~1(d). For the model in Eq.~(15), we analytically derive the energies $E_m$ and the phase boundaries in Fig.~2 (Secs.~\ref{sec:reduction} and~\ref{sec:LE}), and study the finite-size effects in Fig.~3 (Secs.~\ref{sec:nearest} and~\ref{sec:actual-K}).

\section{Periodic eigenstates and the bound of \texorpdfstring{$S_L$}{S\_L}}
\label{sec:phase}
\subsection{Periodic Eigenstates of the Hamiltonian in Eq.~(1)}
For the Hamiltonian in Eq.~(1) of the main text, the eigenvalue equation under the periodic boundary conditions (PBC) reads
\begin{equation}
 E\psi_n=e^{h_{n-1}}\psi_{n-1}+e^{-h_n}\psi_{n+1},\qquad
 \psi_{n+L}=\psi_n,\qquad h_0=h_L .
\end{equation}
Writing $\psi_n=\exp(\sum_{j=1}^{n-1}h_j)\varphi_n$ gives the free-chain equation. The factors on the closing bond give the boundary conditions on $\varphi_n$
\begin{equation}
 E\varphi_n=\varphi_{n-1}+\varphi_{n+1},\qquad
 \varphi_{L+1}=e^{-S_L}\varphi_1,\quad \varphi_0=e^{S_L}\varphi_L,\qquad
 S_L=\sum_{j=1}^L h_j .
\end{equation}
The corresponding solutions are
\begin{gather}
 \varphi_n=e^{iq_k(n-1)-(n-1)S_L/L},\qquad
 q_k=2\pi k/L,\qquad k=0,\ldots,L-1, \label{eq:free-ring-a}\\
 E_k=2\cos(q_k+iS_L/L). \label{eq:free-ring-b}
\end{gather}
For $x_n=\theta+(n-1)\alpha$ with $\alpha=(\sqrt5-1)/2$, we take $h_n=\ln[f(x_{n+1})/f(x_n)]$. Each intermediate term $\ln f(x_j)$ in $\sum_j h_j$ occurs twice with opposite signs. Hence
\begin{gather}
 \sum_{j=1}^{n-1}h_j=\ln\frac{f(x_n)}{f(x_1)}, \label{eq:f-cancellation-a}\\
 S_L=\ln\frac{f(x_{L+1})}{f(x_1)}. \label{eq:f-cancellation-b}
\end{gather}
This gives Eq.~(4) of the main text, meaning all eigenstates share the same spatial profile $f(x_n)e^{-(n-1)S_L/L}$.

Generally, we consider a function $f(x)$ satisfying the following conditions: i) it is non-negative and periodic with $f(x+1)=f(x)$; ii) it has finitely many poles and zeros, with at least one pole, and is continuous away from the pole(s); iii) near any given pole $p$,  $f(x)\propto d(x,p)^{-\kappa_p}$ with $\kappa_p>1/2$, where $d(x,y)=\min_{l\in\mathbb Z}|x-y-l|
$; iv) near any given zero $z$, $f(x)\propto d(x,z)^{\tau_z}$ with $\tau_z>0$.

\subsection{The bound of \texorpdfstring{$S_L$}{S\_L}}
Let $\mathcal S$ be the set of poles and zeros of $f$ in one period. We consider $\theta\in[0,1)$ and define $d(x,\mathcal S)=\min_{s\in\mathcal S}d(x,s)$. To obtain the bound of $S_L$, we impose two conditions on $\theta$, both of which hold for almost every $\theta$.

\paragraph{Exact coincidences.}
We first exclude $\theta$ for which $x_n$ coincides with a pole or a zero. Since $x_n=\theta+(n-1)\alpha$, this occurs precisely when
$\theta\equiv s-(n-1)\alpha\pmod 1$ for some $s\in\mathcal S$ and $n=0,1,2,\ldots$.
For each $n$, only finitely many values of $\theta$ satisfy this condition. The excluded set for all $n$ is therefore countable and has measure zero.

\paragraph{Rate of approach.}
Fix any $\Lambda>1$. We next exclude $\theta$ for which $d(x_n,\mathcal S)<n^{-\Lambda}$ holds for infinitely many $n$. For each $n\ge1$, define
$\mathcal A_n=\bigl\{\theta\in[0,1): d(x_n,\mathcal S)<n^{-\Lambda}\bigr\}$.
For each $s\in\mathcal S$, the set of $\theta$ satisfying $d(x_n,s)<n^{-\Lambda}$ has measure at most $2n^{-\Lambda}$. Hence
\begin{equation}
 \operatorname{meas}(\mathcal A_n)\le 2|\mathcal S|n^{-\Lambda},\qquad
 \sum_{n=1}^{\infty}\operatorname{meas}(\mathcal A_n)
 \le 2|\mathcal S|\sum_{n=1}^{\infty}n^{-\Lambda}<\infty .
 \label{eq:phase-measure}
\end{equation}
Here $\operatorname{meas}(\mathcal A_n)$ denotes the Lebesgue measure of $\mathcal A_n$
and $|\mathcal S|$ is the number of poles and zeros in one period. For any given $N\ge 1$, the set
$\bigcup_{n=N}^{\infty}\mathcal A_n$ consists of
$\theta$ for which $d(x_n,\mathcal S)<n^{-\Lambda}$
holds for at least one $n\ge N$.
The intersection
\begin{equation}
 \bigcap_{N=1}^{\infty}\bigcup_{n=N}^{\infty}\mathcal A_n
 =\left\{\theta:\ \forall N\ge1,\ \exists\,n\ge N
 \text{ such that } d(x_n,\mathcal S)<n^{-\Lambda}\right\}
\end{equation}
therefore consists of the $\theta$ for which
$d(x_n,\mathcal S)<n^{-\Lambda}$ holds for infinitely many $n$.
Since the sum in Eq.~\eqref{eq:phase-measure} converges,
the first Borel--Cantelli lemma~\cite[Sec.~2.3]{sm-Durrett2019}
gives
$\operatorname{meas}\left( \bigcap_{N=1}^{\infty} \bigcup_{n=N}^{\infty}\mathcal A_n \right)=0$. Thus, for almost every $\theta$, there exists $n_0\ge2$ such that
$d(x_n,\mathcal S)\ge n^{-\Lambda}$ for $n\ge n_0$.
Since exact coincidences have been excluded, the first $n_0-1$ sites have a positive minimum distance $d_*=\min_{1\le n<n_0}d(x_n,\mathcal S)$. For $n_0\le n\le L$, this gives $d(x_n,\mathcal S)\ge n^{-\Lambda}\ge L^{-\Lambda}$. Once $L^{-\Lambda}\le d_*$, the same lower bound holds on the entire chain,
\begin{equation}
 \min_{1\le n\le L}d(x_n,\mathcal S)\ge L^{-\Lambda}
 \qquad\text{for all sufficiently large }L .
 \label{eq:phase-distance-uniform}
\end{equation}
The power laws near a pole $p$ and a zero $z$ give
\begin{equation}
 \ln f(x)=
 \begin{cases}
  -\kappa_p\ln d(x,p)+O(1), & x\to p,\\
  \tau_z\ln d(x,z)+O(1), & x\to z .
 \end{cases}
 \label{eq:f-orders}
\end{equation}
Away from the poles and zeros, $\ln f$ is bounded. Since Eq.~\eqref{eq:phase-distance-uniform} gives $-\ln d(x_n,s)\le\Lambda\ln L$ for every site and every $s\in\mathcal S$, Eq.~\eqref{eq:f-orders} implies
\begin{equation}
 \max_{1\le n\le L}|\ln f(x_n)|=O(\ln L).
 \label{eq:zero-profile-rate}
\end{equation}
Applying this bound to the two endpoints in Eq.~\eqref{eq:f-cancellation-b}, we obtain
\begin{gather}
 |S_L|\le |\ln f(x_{L+1})|+|\ln f(x_1)|=O(\ln L), \label{eq:bridge-log-bound-a}\\
 \frac{|S_L|}{L}=O\!\left(\frac{\ln L}{L}\right)\longrightarrow0 . \label{eq:bridge-log-bound-b}
\end{gather}
The exponential factor in Eq.~(4) of the main text therefore has a vanishing decay rate.

\section{Fractal dimension and peak amplitudes}
\label{sec:concentration}
\subsection{Participation number and fractal dimension}
We derive Eq.~(7) of the main text for an arbitrary interval of $R$ consecutive sites. This result will also be used in Secs.~\ref{sec:concentration}B and Sec.~\ref{sec:actual-K}.

For any $x\in[0,1)$, let $t_n=x+(n-1)\alpha$. For any pole $p$ of $f$,
the three-gap theorem gives~\cite[Theorems~2.2 and~3.3]{sm-vanRavenstein1988}
\begin{gather}
 d(t_n,t_{n'})\ge\frac{1}{3R}\quad(n\ne n'), \label{eq:rotation-a}\\
 \min_{1\le n\le R}d(t_n,p)\le\frac{3}{R}, \label{eq:rotation-b}
\end{gather}
with $n,n'=1,\ldots,R$.
Order the distances of the $R$ sites $\{t_n,n=1,\ldots,R\}$ to a pole $p$ as $d_1\le d_2\le\cdots \le d_R$. The interval of radius $d_j$ centered at $p$ contains
at least $j$ sites $t_n$, satisfying
$d(t_n,t_{n'})\ge 1/(3R)$ for $n\ne n'$. Thus $2d_j\ge(j-1)/(3R)$. Together with Eq.~\eqref{eq:rotation-b}, this gives
\begin{equation}
 d_1\le\frac3R,\qquad d_j\ge\frac{j-1}{6R}\quad(j\ge2),\qquad
 \sum_{n=1}^{R}d(t_n,p)^{-2\kappa_p}
 =d_1^{-2\kappa_p}+\sum_{j=2}^{R}d_j^{-2\kappa_p}
 \le d_1^{-2\kappa_p}+C_pR^{2\kappa_p}
 \le C'_p d_1^{-2\kappa_p}.
 \label{eq:one-pole}
\end{equation}
Here $C_p$ and $C'_p$ depend only on $p$ and its exponent.
The sum $\sum_{j=2}^{R}d_j^{-2\kappa_p}$ is bounded by
$(6R)^{2\kappa_p}\sum_{j=1}^{\infty}j^{-2\kappa_p}$, where the series converges for $\kappa_p>1/2$.
The last inequality uses $d_1\le3/R$.
Choose a sufficiently small $\rho>0$ such that the
neighborhoods $d(x,p)<\rho$ of different poles do not
overlap. By Eq.~\eqref{eq:f-orders}, for each pole $p$,
there exist positive constants $A_p$ and $B_p$ such that
\begin{equation}
 A_p d(x,p)^{-2\kappa_p}
 \le f(x)^2\le B_p d(x,p)^{-2\kappa_p},
 \qquad 0<d(x,p)<\rho.
 \label{eq:pole-bounds}
\end{equation}

Let $t_{n_p}$ be the point closest to $p$, with
$d(t_{n_p},p)=d_1$. Choose $R_0$ such that
$3/R_0<\rho$. For $R\ge R_0$, we have
$d_1\le 3/R<\rho$, so that $t_{n_p}$ lies within
the neighborhood of $p$.
Using Eqs.~\eqref{eq:one-pole} and~\eqref{eq:pole-bounds},
we obtain
\begin{equation}
 \begin{aligned}
\sum_{n:\,d(t_n,p)<\rho}f(t_n)^2
 &\le B_p\sum_{j=1}^{R}d_j^{-2\kappa_p}
 \le B_p C_p' d_1^{-2\kappa_p}\\
 &\le \frac{B_p C_p'}{A_p}f(t_{n_p})^2
 \le \frac{B_p C_p'}{A_p}\max_{1\le n\le R}f(t_n)^2.
 \end{aligned}
\end{equation}

Outside these neighborhoods, $f$ is bounded, so the remaining sites contribute at most $O(R)$ to the sum of $f(t_n)^2$. On the other hand,
$\max_{1\le n\le R}f(t_n)^2 \ge f(t_{n_p})^2 \ge A_p\left(\frac{R}{3}\right)^{2\kappa_p}$.
Since $\kappa_p>1/2$, the ratio of this $O(R)$ contribution to the largest weight is $O(R^{1-2\kappa_p})$ and tends to zero. Adding the contributions from all pole neighborhoods and the remaining sites, we obtain
\begin{equation}
 \sum_{n=1}^{R}f(t_n)^2
 \le B_f\max_{1\le n\le R}f(t_n)^2,
 \label{eq:interval-concentration}
\end{equation}
where $B_f$ depends on $f$ and $\alpha$, but not
on $x$ or $R$. For $R<R_0$, the same bound follows
from
$\sum_{n=1}^{R}f(t_n)^2\le R_0\max_{1\le n\le R}f(t_n)^2$
by choosing $B_f\ge R_0$.

For the entire chain, we set $R=L$ and $x=\theta$ in Eq.~\eqref{eq:interval-concentration}, so that $t_n=x_n$.
Since $\sum_{n=1}^{L}f(x_n)^4\ge\bigl[\max_{1\le n\le L}f(x_n)^2\bigr]^2$,
the participation number and the fractal dimension satisfy
\begin{gather}
 K_2(L)=\frac{\bigl(\sum_{n=1}^{L}f(x_n)^2\bigr)^2}
                  {\sum_{n=1}^{L}f(x_n)^4}\le B_f^2, \label{eq:K-profile-a}\\
 0\le D_2(L)=\frac{\ln K_2(L)}{\ln L}
 \le\frac{2\ln B_f}{\ln L}\longrightarrow0. \label{eq:K-profile-b}
\end{gather}
For an interval $I_b$ of $R_b$ sites starting at $n_b$, setting $R=R_b$ and $x=x_{n_b}$ in Eq.~\eqref{eq:interval-concentration} gives
\begin{gather}
 \sum_{n\in I_b}f(x_n)^2\le B_f\max_{n\in I_b}f(x_n)^2, \label{eq:block-a}\\
 K_b^{(0)}=\frac{\bigl(\sum_{n\in I_b}f(x_n)^2\bigr)^2}
                   {\sum_{n\in I_b}f(x_n)^4}\le B_f^2. \label{eq:block-b}
\end{gather}
The same $B_f$ applies to every interval, irrespective of its position or length.

\subsection{Influence of \texorpdfstring{$S_L$}{S\_L}}
\label{sec:bridge}
To estimate the influence of $e^{-2(n-1)S_L/L}$ on the fractal dimension, we divide the chain into $J$ intervals of nearly equal length, with
$J=\lceil1+2|S_L|\rceil$.
For any two sites $n,n'\in I_b$, this choice gives
$2|n-n'|\,|S_L|/L\le 2(\lceil L/J\rceil-1)|S_L|/L\le1$.
Thus the largest value of $e^{-2(n-1)S_L/L}$ in $I_b$ is at most $e$ times its smallest value.
Using Eq.~\eqref{eq:block-a}, we obtain
\begin{equation}
 \begin{aligned}
 \sum_{n\in I_b} f(x_n)^2 e^{-2(n-1)S_L/L}
 &\le B_f\left(\max_{n\in I_b} f(x_n)^2\right)
          \left(\max_{n\in I_b} e^{-2(n-1)S_L/L}\right)\\
 &\le eB_f\max_{n\in I_b}\left[f(x_n)^2 e^{-2(n-1)S_L/L}\right].
 \end{aligned}
\end{equation}
As in Eq.~\eqref{eq:K-profile-a}, this gives $K_b\le e^2B_f^2$ for the participation number in $I_b$.
Let $P_b$ be the probability of finding the particle in $I_b$.
The participation number of the entire chain then satisfies
\begin{equation}
 \frac1{K_2}=\sum_{b=1}^{J}\frac{P_b^2}{K_b}
 \ge\frac{1}{e^2B_f^2}\sum_{b=1}^{J}P_b^2
 \ge\frac{1}{e^2B_f^2J},\qquad
 K_2\le e^2B_f^2J\le2e^2B_f^2(1+|S_L|).
 \label{eq:bridge-K}
\end{equation}
Here we used $\sum_b P_b=1$ and the Cauchy--Schwarz
inequality $\sum_b P_b^2\ge1/J$. Since $|S_L|=O(\ln L)$, we have $K_2=O(\ln L)$ and hence $D_2=\ln K_2/\ln L\to0$ for all $k$.

\subsection{Amplitude drop next to a peak}
For the single pole in Eq.~(5) of the main text, let $n_*$ minimize $d(x_n,p)$ over the $L$ sites. Equation~\eqref{eq:rotation-b} gives $d(x_{n_*},p)\le3/L$ and hence $f(x_{n_*})\ge c_pL^{\kappa_p}$. $x_{n_*\pm 1}$ satisfy
$d(x_{n_*\pm1},p)=d(\alpha,0)+O(L^{-1})=1-\alpha+O(L^{-1})$.
Thus both neighboring amplitudes remain bounded, giving Eq.~(10) of the main text,
\begin{equation}
 \frac{f(x_{n_*})}{\max\{f(x_{n_*-1}),f(x_{n_*+1})\}}
 \ge cL^{\kappa_p},
 \label{eq:peak-height}
\end{equation}
where $c>0$ is independent of $L$.

We now consider a secondary peak at $n'_\ast$, as
illustrated in Fig.~1(c) of the main text, for which
$d(x_{n'_\ast},p)$ is of the same order as
$d(x_{n_\ast},p)$. This implies
$d(x_{n'_\ast},p)\le C'd(x_{n_\ast},p) \le \frac{3C'}{L}$,
where $C'>1$ is independent of $L$.
Equation~\eqref{eq:f-orders} then gives
$f(x_{n'_\ast})\ge c'_p L^{\kappa_p}$.
The neighboring sites satisfy
$d(x_{n'_\ast\pm1},p) =d(\alpha,0)+O(L^{-1}) =1-\alpha+O(L^{-1})$.
Thus both neighboring amplitudes remain bounded,
giving
\begin{equation}
 \frac{f(x_{n'_\ast})}
 {\max\{f(x_{n'_\ast-1}),f(x_{n'_\ast+1})\}}
 \ge c'L^{\kappa_p},
\end{equation}
where $c'>0$ is independent of $L$.

Since $e^{\pm S_L/L}\to1$, the exponential factor
in Eq.~(4) of the main text does not affect the
asymptotic behavior of the amplitude ratio
between neighboring sites.

\section{Lyapunov exponents}
\label{sec:LEs}
We calculate the Lyapunov exponents (LEs) at $E_k$ using Eqs.~(11)--(13) of the main text. On the infinite quasiperiodic chain, $x_0=\theta-\alpha$. With
$G_n^{(f)}=\operatorname{diag}[f(x_n),f(x_{n-1})]$ and
$A_E=\left(\begin{smallmatrix}E&-1\\1&0\end{smallmatrix}\right)$,
the transfer matrix and its product are
\begin{gather}
 M_n^{(f)}=
 \begin{pmatrix}
 E f(x_{n+1})/f(x_n)&-f(x_{n+1})/f(x_{n-1})\\
 1&0
 \end{pmatrix}
 =G_{n+1}^{(f)}A_E(G_n^{(f)})^{-1}, \label{eq:profile-matrices-a}\\
 M_L^{(f)}\cdots M_1^{(f)}
 =G_{L+1}^{(f)}A_E^L(G_1^{(f)})^{-1}. \label{eq:profile-matrices-b}
\end{gather}
For either singular value $\sigma_i$ ($i=1,2$), using the singular-value inequality~\cite{sm-Higham2021}
$\sigma_i(ABC)\le\|A\|\sigma_i(B)\|C\|$
for both
$M_L^{(f)}\cdots M_1^{(f)}
=G_{L+1}^{(f)}A_E^L(G_1^{(f)})^{-1}$
and its equivalent form
$A_E^L=(G_{L+1}^{(f)})^{-1}
(M_L^{(f)}\cdots M_1^{(f)})G_1^{(f)}$,
we obtain
\begin{equation}
 \frac{\sigma_i(A_E^L)}{\|(G_{L+1}^{(f)})^{-1}\|\,\|G_1^{(f)}\|}
 \le \sigma_i(M_L^{(f)}\cdots M_1^{(f)})
 \le \|G_{L+1}^{(f)}\|\,\|(G_1^{(f)})^{-1}\|\,\sigma_i(A_E^L).
 \label{eq:general-transfer-norm-bounds}
\end{equation}
Since $G_{L+1}^{(f)}$ is diagonal, applying Eq.~\eqref{eq:zero-profile-rate} gives
\begin{align}
 \ln\|G_{L+1}^{(f)}\|
 &=\max_{j\in\{L,L+1\}}\ln f(x_j)=O(\ln L), \label{eq:endpoint-norms-a}\\
 \ln\|(G_{L+1}^{(f)})^{-1}\|
 &=-\min_{j\in\{L,L+1\}}\ln f(x_j)=O(\ln L). \label{eq:endpoint-norms-b}
\end{align}
For a fixed $\theta$ satisfying the conditions in Sec.~\ref{sec:phase}, $f(x_0)$ and $f(x_1)$ are finite and positive.
Thus $\ln\|G_1^{(f)}\|$ and $\ln\|(G_1^{(f)})^{-1}\|$ are constants independent of $L$.
Taking logarithms in Eq.~\eqref{eq:general-transfer-norm-bounds} and dividing by $L$, we obtain
\begin{equation}
 \frac{1}{L}\ln\sigma_i(M_L^{(f)}\cdots M_1^{(f)})
 =\frac{1}{L}\ln\sigma_i(A_E^L)
 +O\!\left(\frac{\ln L}{L}\right),\qquad i=1,2.
\end{equation}
The eigenvalues of $A_E$ are $(E\pm\sqrt{E^2-4})/2$. By Gelfand's formula,
\begin{equation}
 \lim_{L\to\infty}\frac{\ln\sigma_1(A_E^L)}{L}
 =\ln\max_{\pm}\left|\frac{E\pm\sqrt{E^2-4}}{2}\right|
 =|\operatorname{Re}\operatorname{arccosh}(E/2)|.
\end{equation}
Since $\det A_E=1$, we have
$\sigma_1(A_E^L)\sigma_2(A_E^L)=1$.
Hence
\begin{gather}
 \ell_{1,2}^{(f)}(E)=\lim_{L\to\infty}\frac{\ln\sigma_{1,2}(A_E^L)}{L}
 =\pm|\operatorname{Re}\operatorname{arccosh}(E/2)|, \label{eq:general-bulk-LE-a}\\
 \gamma_f(E)=\min_i|\ell_i^{(f)}(E)|=|\operatorname{Re}\operatorname{arccosh}(E/2)|. \label{eq:general-bulk-LE-b}
\end{gather}
Substituting the eigenenergies
$E_k=2\cos(q_k+iS_L/L)$ in Eq.~\eqref{eq:free-ring-b}
into Eq.~\eqref{eq:general-bulk-LE-b} and using
Eq.~\eqref{eq:bridge-log-bound-b}, we obtain
\begin{equation}
 \gamma_f(E_k)
 =\frac{|S_L|}{L}
 =O\!\left(\frac{\ln L}{L}\right)
 \longrightarrow 0
\end{equation}
for all $k$ in the thermodynamic limit.

\section{Models in Figure~1 of the main text}
\label{sec:comparison}
In this section, we introduce the models compared in Fig.~1(d) of the main text.

\paragraph{Long-range Aubry--Andr\'e--Harper model.}
Under PBC, the eigenvalue equation with power-law hopping reads~\cite{sm-Saha2019}
\begin{equation}
 E\psi_n=W\cos[2\pi(\vartheta+(n-1)\alpha)]\psi_n
 -\sum_{d=1}^{\lceil L/2\rceil-1}\frac{\psi_{n+d}+\psi_{n-d}}{d^s},
 \qquad\psi_{n+L}=\psi_n.
 \label{eq:AAH}
\end{equation}
Here $W$ and $\vartheta$ are the amplitude and phase of the onsite potential. The hopping exponent $s$ sets the typical power-law decay $r^{-s}$~\cite{sm-Saha2019}. In Fig.~1(d) of the main text, we take $W=5$,
$s=1.3$, and $\vartheta=0.173-\alpha L/2$.
\paragraph{Oscillating potential.}
The half-line model in Ref.~\cite{sm-Simonov2016} is given by
\begin{equation}
 H=-\partial_x^2+q_{\rm per}(x)+\frac{c\sin(2\omega x+\delta)}{x^\gamma}+q_1(x),
 \qquad\tfrac12<\gamma<1.
 \label{eq:WvN}
\end{equation}
Here $q_{\rm per}$ is periodic and $q_1$ is integrable. Under the conditions of Ref.~\cite{sm-Simonov2016}, the decaying solution at a critical energy has the envelope $\exp[-C x^{1-\gamma}]$ and is a bound state for an appropriate boundary condition at the origin. To illustrate this decay on a lattice, we use
\begin{gather}
 \psi_n=e^{-0.7[n^{0.4}-1]}\cos[\pi(n-1)/3], \label{eq:oscillating-state-a}\\
 U_n=1-\frac{\psi_{n-1}+\psi_{n+1}}{\psi_n},\qquad
 n\ge1,\quad\psi_0=0. \label{eq:oscillating-state-b}
\end{gather}
Substitution gives $\psi_{n-1}+\psi_{n+1}+U_n\psi_n=E\psi_n$, with $E=1$.
\paragraph{Random gauge model.}
For the random imaginary gauge model in Ref.~\cite{sm-Longhi2025}, we use the periodic equation
\begin{equation}
 E\psi_n=J(e^{\eta_{n-1}}\psi_{n-1}+e^{-\eta_n}\psi_{n+1}),\qquad
 \psi_{n+L}=\psi_n.
 \label{eq:random}
\end{equation}
We randomly permute $L/2$ values of $+0.4$ and $L/2$ values of $-0.4$ for $\eta_n$. Since $\sum_n\eta_n=0$, Eq.~\eqref{eq:free-ring-a} gives $|\psi_n|\propto e^{X_n}$ with $X_n=\sum_{j=1}^{n-1}\eta_j$. 

From a fixed site, $X_n$ is a random walk conditioned to return to zero after $L$ steps. Its rescaled limit is a Brownian bridge. Let $n_{\max}$ denote the site where $X_n$ reaches its maximum. The process $X_{n_{\max}}-X_{n_{\max}+r}$ converges to a Brownian excursion after appropriate rescaling~\cite{sm-Vervaat1979,sm-Lupu2015}. Thus, the typical logarithmic amplitude ratio grows as $\sqrt{r}$ for $1\ll r\ll L$, giving
$(|\psi_{n_{\max}+r}|/|\psi_{n_{\max}}|)_{\mathrm{typ}}\sim e^{-C\sqrt{r}}$ with $C>0$.

\section{Effective model and the energies \texorpdfstring{$E_m$}{Em} of the three-orbital chain}
\label{sec:reduction}
\subsection{Elimination of the \texorpdfstring{$B$ and $C$}{B and C} orbitals}
Writing $q_n=V\cos(2\pi x_n)$, we obtain from Eq.~(15) of the main text
\begin{align}
 E\psi^a_n&=\psi^a_{n-1}+\psi^a_{n+1}+\psi^b_{n-1}-\psi^c_n, \label{eq:orbital-equations-a}\\
 E\psi^b_n&=(q_n+1)\psi^b_n+\psi^a_n, \label{eq:orbital-equations-b}\\
 E\psi^c_n&=q_n \psi^c_n+\psi^a_{n+1}. \label{eq:orbital-equations-c}
\end{align}
At energies different from every $q_n$ and $q_n+1$, the $B$ and $C$ equations give
$\psi^b_n=\frac{\psi^a_n}{E-q_n-1},\; \psi^c_n=\frac{\psi^a_{n+1}}{E-q_n}$.
Substituting into the $A$ equation gives
\begin{equation}
 E\psi^a_n=r_{n-1}(E)\psi^a_{n-1}+r_n(E)^{-1}\psi^a_{n+1},\qquad
 r_n(E)=\frac{E-q_n}{E-q_n-1}.
 \label{eq:reduced-SM}
\end{equation}
To avoid singularities in the effective hopping
and its inverse, we choose 
$\theta$ in $x_n$ such that $q_i\ne q_j+1$ for all $i,j$. This condition excludes only countably many
$\theta$. The logarithm of the hopping magnitude is
\begin{equation}
 h_E(x_n)=\ln|r_n(E)|=\ln|E-V\cos(2\pi x_n)|-\ln|E-1-V\cos(2\pi x_n)|.
 \label{eq:h-reduced}
\end{equation}
Thus the energy determines the positions of the logarithmic singularities.

\subsection{Derivation of Eq.~(21) of the main text}
For $V>1/2$ and $1-V<E<V$, both logarithms in Eq.~\eqref{eq:h-reduced} have singularities. Write
\begin{gather}
 2\pi\beta_0(E)=\arccos(E/V), \label{eq:sm-betas-a}\\
 2\pi\beta_1(E)=\arccos[(E-1)/V]. \label{eq:sm-betas-b}
\end{gather}
Since $0<\beta_0<\beta_1<1/2$, the condition $\beta_0(E_m)+\beta_1(E_m)\equiv m\alpha\pmod1$ is equivalent to $\beta_0(E_m)+\beta_1(E_m)=s_m$, with $s_m=m\alpha-\lfloor m\alpha\rfloor$ and $m\ne0$. Let $t=\pi s_m$ and $\Delta=\pi[\beta_1(E_m)-\beta_0(E_m)]$. Subtracting and adding the equations $E_m=V\cos(t-\Delta)$ and $E_m-1=V\cos(t+\Delta)$ gives
\begin{gather}
 1=2V\sin t\sin\Delta, \label{eq:sm-sum-diff-a}\\
 2E_m-1=2V\cos t\cos\Delta . \label{eq:sm-sum-diff-b}
\end{gather}
For $1-V<E<V$, we have
$-1<(E-1)/V<E/V<1$.
Since $\arccos$ is strictly decreasing, we obtain
$0<t-\Delta<t+\Delta<\pi$,
which gives $0<\Delta<\min(t,\pi-t)$. Since the sine function is strictly increasing on $[0,\pi/2]$ and $\sin(\pi-t)=\sin t$, this implies
$\sin\Delta<\sin t$.
Substituting $\sin\Delta=1/(2V\sin t)$ yields the condition $2V\sin^2 t>1$. Eliminating $\Delta$ from Eqs.~\eqref{eq:sm-sum-diff-a}--\eqref{eq:sm-sum-diff-b} and using $\cos\Delta>0$, we obtain
\begin{equation}
 E_m=\frac12+\cot(\pi s_m)\sqrt{V^2\sin^2(\pi s_m)-\frac14},
 \qquad 2V\sin^2(\pi s_m)>1 .
 \label{eq:sm-Em}
\end{equation}
For $1-V<E<V$, differentiating Eqs.~\eqref{eq:sm-betas-a}--\eqref{eq:sm-betas-b} gives
\begin{equation}
 \frac{d}{dE}\bigl[\beta_0(E)+\beta_1(E)\bigr]
 =-\frac{1}{2\pi}\left[
 \frac{1}{\sqrt{V^2-E^2}}+
 \frac{1}{\sqrt{V^2-(E-1)^2}}\right]<0.
\end{equation}
Thus $\beta_0(E)+\beta_1(E)$ is continuous and strictly decreasing on $(1-V,V)$.
Since $s_m$ are dense in $(0,1)$, it follows that $E_m$ are dense in $(1-V,V)$.

\subsection{Periodic eigenstates}
Define $D_1=1$ and $D_{n+1}=r_n(E)D_n$. Substitution of $\psi_n^a=D_n\varphi_n$ into Eq.~\eqref{eq:reduced-SM} gives $E\varphi_n=\varphi_{n-1}+\varphi_{n+1}$. The periodic boundary conditions on $\psi_n^a$ imply
\begin{align}
 \varphi_{L+1}
 &=\left[\prod_{j=1}^{L}r_j(E)\right]^{-1}\varphi_1, \label{eq:twisted-boundary-a}\\
 \varphi_0
 &=\left[\prod_{j=1}^{L}r_j(E)\right]\varphi_L. \label{eq:twisted-boundary-b}
\end{align}
The free-chain solution
$\varphi_n\propto z^{-(n-1)}$ satisfies the boundary conditions in Eqs.~\eqref{eq:twisted-boundary-a}--\eqref{eq:twisted-boundary-b}
provided that
\begin{equation}
 E=z+z^{-1},\qquad
 z^L=\prod_{j=1}^{L}r_j(E).
 \label{eq:periodic}
\end{equation}
The corresponding $A$-orbital eigenstate is therefore
\begin{equation}
 \psi_n^a=\psi_1^a z^{-(n-1)}
 \prod_{j=1}^{n-1}r_j(E).
 \label{eq:periodic-state}
\end{equation}
Taking absolute values in Eqs.~\eqref{eq:periodic} and~\eqref{eq:periodic-state} and using $h_E(x_n)=\ln|r_n(E)|$ gives
\begin{gather}
 S_L(E)=\sum_{j=1}^{L}h_E(x_j)=L\ln|z|, \label{eq:h-actual-a}\\
 \ln|\psi^a_n/\psi^a_1|=\sum_{j=1}^{n-1}h_E(x_j)-(n-1)S_L(E)/L. \label{eq:h-actual-b}
\end{gather}

\section{Lyapunov exponents and analytic spectral boundaries}
\label{sec:LE}
We calculate the LEs of the reduced model and its dual from Eqs.~(24) and (25) of the main text and obtain the phase boundaries in Fig.~2(a).

Throughout this section, we use the following notation
\begin{align}
 \chi_t(E)&=\left|\operatorname{Re}
 \operatorname{arccosh}(E/t)\right|,\qquad t>0,
 \label{eq:chi-definition}\\
 a&=\chi_V(E),\qquad
 b=\chi_V(E-1),\qquad
 k=\chi_2(E).
 \label{eq:abk-definitions}
\end{align}

\subsection{Lyapunov exponent of the reduced model}
Equation~\eqref{eq:periodic-state} gives Eq.~(22) of the main text,
\begin{equation}
 \psi^a_{n+1}=z^{-1}r_n\psi^a_n,
 \label{eq:reduce}
\end{equation}
with scalar transfer matrix $M_n(E;z)=r_n(E)/z$. Its product is
\begin{equation}
 \mathcal M_L(E;z)=\prod_{n=1}^{L}M_n(E;z)
 =z^{-L}\prod_{n=1}^{L}\frac{E-q_n}{E-1-q_n}.
 \label{eq:original-transfer-LE}
\end{equation}
To calculate the LE, we keep $E$ and $z$ fixed with
$E=z+z^{-1}$ and let the propagation distance $L$ tend to
infinity along the infinite chain.
Since $\mathcal M_L(E;z)$ is a scalar, its only
singular value is $|\mathcal M_L(E;z)|$.
Using $h_E(x_n)=\ln|r_n(E)|$, we obtain
\begin{equation}
 \ell(E;z)=\lim_{L\to\infty}\frac{\ln|\mathcal M_L(E;z)|}{L}
 =\lim_{L\to\infty}\frac1L\sum_{n=1}^L h_E(x_n)-\ln|z|.
 \label{eq:log-transfer-SM}
\end{equation}
Since $h_E(x)$ is integrable for any fixed $E$,
the ergodic theorem~\cite{sm-Birkhoff1931} gives,
for almost every initial phase $\theta$,
\begin{equation}
 \lim_{L\to\infty}\frac{1}{L}\sum_{n=1}^L h_E(x_n)=\int_0^1 h_E(x)\,dx.
\end{equation}
To evaluate the two logarithmic terms in $h_E(x)$,
we use Jensen's formula~\cite{sm-Jensen1899},
\begin{equation}
 \int_0^1\ln|E-t\cos(2\pi x)|\,dx
 =\ln(t/2)+\chi_t(E).
 \label{eq:log-integral}
\end{equation}
Applying Eq.~\eqref{eq:log-integral} to the two terms
separately, we obtain
\begin{equation}
 \begin{aligned}
 \int_0^1 h_E(x)\,dx
 &=\int_0^1\ln|E-V\cos(2\pi x)|\,dx\\
 &\quad-\int_0^1\ln|E-1-V\cos(2\pi x)|\,dx\\
 &=\left[\ln(V/2)+a\right]
 -\left[\ln(V/2)+b\right]\\
 &=a-b.
 \end{aligned}
 \label{eq:h-integral}
\end{equation}
Substituting this result into
Eq.~\eqref{eq:log-transfer-SM} gives
$\ell(E;z)=a-b-\ln|z|$.
Since $E=z+z^{-1}=2\cosh(\ln z)$, we have
\begin{equation}
 \bigl|\ln|z|\bigr|=\chi_2(E)\equiv k.
 \label{eq:free-rates-SM}
\end{equation}
For the scalar transfer matrix, Eq.~(11) of the main text gives
\begin{equation}
 \gamma(E;z)=|\ell(E;z)|=\bigl|a-b-\ln|z|\bigr|.
 \label{eq:LE}
\end{equation}

\subsection{Lyapunov exponent of the dual model}
\paragraph{Fourier equation and transfer matrix.}
To derive Eq.~(23) of the main text, we perform
the Fourier transform
\begin{align}
 \psi_n^a&=e^{i(n-1)\vartheta_0}\sum_{j\in\mathbb Z}u_j e^{2\pi i jx_n}, \label{eq:Fourier-expansion-SM-a}\\
 \psi_{n+1}^a&=e^{i(n-1)\vartheta_0}\sum_{j\in\mathbb Z}e^{i\vartheta_j}u_j e^{2\pi i jx_n}, \label{eq:Fourier-expansion-SM-b}
\end{align}
where $u_j$ are the Fourier coefficients and $x_n=\theta+(n-1)\alpha$.
Since $x_{n+1}=x_n+\alpha$, the shift by one site gives the factor
$e^{i\vartheta_j}$ with $\vartheta_j=\vartheta_0+2\pi j\alpha$.
Using $r_n=(E-q_n)/(E-1-q_n)$, we rewrite
Eq.~\eqref{eq:reduce} as
\begin{equation}
 E(\psi_{n+1}^a-z^{-1}\psi_n^a)-\psi_{n+1}^a
 =q_n(\psi_{n+1}^a-z^{-1}\psi_n^a).
 \label{eq:first-order-dual}
\end{equation}
Substituting both expressions in Eqs.~\eqref{eq:Fourier-expansion-SM-a}--\eqref{eq:Fourier-expansion-SM-b} into
Eq.~\eqref{eq:first-order-dual} and defining $g_j=g(\vartheta_j)=e^{i\vartheta_j}-z^{-1}$,
we obtain
\begin{equation}
 \sum_j(Eg_j-e^{i\vartheta_j})u_j e^{2\pi i jx_n}
 =q_n\sum_jg_ju_j e^{2\pi i jx_n}.
 \label{eq:Fourier-intermediate-SM}
\end{equation}
Using $q_n=V\cos(2\pi x_n)$, the right-hand side
can be written as
\begin{equation}
 \begin{aligned}
 &q_n\sum_jg_ju_j e^{2\pi i jx_n}\\
 &=\frac V2\sum_jg_ju_j
 \left[e^{2\pi i(j+1)x_n}
 +e^{2\pi i(j-1)x_n}\right]\\
 &=\frac V2\sum_j
 (g_{j+1}u_{j+1}+g_{j-1}u_{j-1})
 e^{2\pi i jx_n}.
 \end{aligned}
\end{equation}
Equating the coefficients of $e^{2\pi i jx_n}$
on both sides of Eq.~\eqref{eq:Fourier-intermediate-SM}
gives
\begin{equation}
 (Eg_j-e^{i\vartheta_j})u_j
 =\frac V2(g_{j+1}u_{j+1}+g_{j-1}u_{j-1}),
 \label{eq:Fourier-coefficients-SM}
\end{equation}
which is Eq.~(23) of the main text.
Solving Eq.~\eqref{eq:Fourier-coefficients-SM} for $u_{j+1}$ gives the transfer matrix

\begin{equation}
 \widetilde M_j(E;z)=
 \begin{pmatrix}
 \dfrac{2(Eg_j-e^{i\vartheta_j})}{Vg_{j+1}}
 &-\dfrac{g_{j-1}}{g_{j+1}}\\[3pt]
 1&0
 \end{pmatrix}.
 \label{eq:dual-step-SM}
\end{equation}
Let $\widetilde{\mathcal M}_L=\widetilde M_L\cdots\widetilde M_1$.
Following Eqs.~(11) and~(12) of the main text, we define the dual LE as
\begin{gather}
 \widetilde\gamma(E;z)=\min_{i=1,2}|\widetilde\ell_{i,z}(E)|, \label{eq:dual-LE-definition-SM-a}\\
 \widetilde\ell_{i,z}(E)=\lim_{L\to\infty}\frac1L
 \ln\sigma_i(\widetilde{\mathcal M}_L). \label{eq:dual-LE-definition-SM-b}
\end{gather}

\paragraph{Scalar and matrix contributions.}
We remove the scalar denominator by defining
\begin{align}
 B_j&=g_{j+1}\widetilde M_j
 =\begin{pmatrix}
 2(Eg_j-e^{i\vartheta_j})/V&-g_{j-1}\\
 g_{j+1}&0
 \end{pmatrix}, \label{eq:dual-analytic-matrix-a}\\
 \mathcal B_L&=B_L\cdots B_1. \label{eq:dual-analytic-matrix-b}
\end{align}
Each removed factor is a scalar, so, whenever these factors are nonzero,
\begin{equation}
 \ln\sigma_i(\widetilde{\mathcal M}_L)
 =-\sum_{j=1}^{L}\ln|g_{j+1}|
 +\ln\sigma_i(\mathcal B_L),\qquad i=1,2.
 \label{eq:dual-log-transfer}
\end{equation}
For the term $\sum_{j=1}^{L}\ln|g_{j+1}|$, the ergodic theorem~\cite{sm-Birkhoff1931}
and Jensen's formula~\cite{sm-Jensen1899} give,
for almost every $\vartheta_0$,
\begin{equation}
 \begin{aligned}
 J_z=\int_0^{2\pi}\ln|e^{i\vartheta}-z^{-1}|\,
                \frac{d\vartheta}{2\pi}
 =\max\{0,-\ln|z|\},\;
 \lim_{L\to\infty}\frac1L\sum_{j=1}^{L}\ln|g_{j+1}|=J_z.
 \end{aligned}
 \label{eq:dual-hopping-average}
\end{equation}

To evaluate the term $\ln\sigma_i(\mathcal B_L)$ in Eq.~\eqref{eq:dual-log-transfer}, define $\omega=2\pi\alpha$. We write $B_j=B(\vartheta_j)$, where
\begin{equation}
 \begin{aligned}
 B(\vartheta)&=e^{i\vartheta}C_1-z^{-1}C_0,\\
 C_1&=\begin{pmatrix}
 2(E-1)/V&-e^{-i\omega}\\ e^{i\omega}&0
 \end{pmatrix},\qquad
 C_0=\begin{pmatrix}2E/V&-1\\1&0\end{pmatrix}.
 \end{aligned}
 \label{eq:dual-B-decomposition}
\end{equation}
We have $\det(C_0)=\det(C_1)=1$. A matrix with determinant one and trace $2\xi$ has eigenvalues $\xi\pm\sqrt{\xi^2-1}$. Thus, writing $\rho(C)$ for the largest modulus of the eigenvalues of $C$, Eqs.~\eqref{eq:chi-definition} and~\eqref{eq:abk-definitions} give
\begin{gather}
 \ln\rho(C_0)=\chi_V(E)=a, \label{eq:dual-constant-rates-a}\\
 \ln\rho(C_1)=\chi_V(E-1)=b. \label{eq:dual-constant-rates-b}
\end{gather}

\paragraph{Singular values of \texorpdfstring{$\mathcal B_L$}{the matrix product}.}
The two singular values of $\mathcal B_L$ satisfy
$\sigma_1(\mathcal B_L)\sigma_2(\mathcal B_L)
=|\det\mathcal B_L|$.
Since $\det B_j=g_{j-1}g_{j+1}$,
Eqs.~\eqref{eq:dual-log-transfer}
and~\eqref{eq:dual-hopping-average} give
\begin{equation}
 \begin{aligned}
 \widetilde\ell_{1,z}(E)+\widetilde\ell_{2,z}(E)
 &=\lim_{L\to\infty}\frac1L
 \ln|\det\mathcal B_L|-2J_z\\
 &=\lim_{L\to\infty}\frac1L
 \sum_{j=1}^L\ln|g_{j-1}g_{j+1}|-2J_z\\
 &=0.
 \end{aligned}
\end{equation}
It follows that $\widetilde\ell_{1,z}(E)=-\widetilde\ell_{2,z}(E)$.
We can therefore calculate the dual LE from the larger singular value of $\mathcal B_L$,
which is its spectral norm $\|\mathcal B_L\|$~\cite[Sec.~7.3]{sm-HornJohnson}.
Equations~\eqref{eq:dual-LE-definition-SM-a}--\eqref{eq:dual-LE-definition-SM-b}, \eqref{eq:dual-log-transfer},
and~\eqref{eq:dual-hopping-average} give
\begin{equation}
 \begin{aligned}
 \widetilde\gamma(E;z)
 &=\lim_{L\to\infty}\frac1L\ln\|\mathcal B_L\|-J_z\\
 &=\mathcal L_B(0)-J_z,
 \end{aligned}
 \label{eq:dual-LE-relation}
\end{equation}
where $\mathcal L_B(0)=\lim_{L\to\infty}\frac1L\ln\|\mathcal B_L\|$. To calculate $\mathcal L_B(0)$, we follow
Avila's global theory ~\cite{sm-Avila2015}
and complexify the phase by replacing
$\vartheta$ with $\vartheta+i\epsilon$. We thus have
\begin{align}
 B_\epsilon(\vartheta)&=B(\vartheta+i\epsilon)
 =e^{-\epsilon+i\vartheta}C_1-z^{-1}C_0, \label{eq:dual-shifted-product-a}\\
 \mathcal B_{L,\epsilon}(\vartheta_0)
 &=B_\epsilon(\vartheta_L)\cdots B_\epsilon(\vartheta_1). \label{eq:dual-shifted-product-b}
\end{align}

For each $\epsilon\in\mathbb R$, we define
\begin{equation}
 \begin{aligned}
 \mathcal L_B(\epsilon)
 &=\lim_{L\to\infty}\frac1L\ln\|\mathcal B_{L,\epsilon}(\vartheta_0)\|\\
 &=\lim_{L\to\infty}\frac1L\int_0^{2\pi}
 \ln\|\mathcal B_{L,\epsilon}(\vartheta)\|
 \,\frac{d\vartheta}{2\pi}.
 \end{aligned}
 \label{eq:dual-complex-phase-LE}
\end{equation}
The second equality holds for almost every
$\vartheta_0$ by the subadditive ergodic
theorem~\cite[Theorem~1.1]{sm-Ruelle1979}.

Using Eq.~\eqref{eq:dual-analytic-matrix-a}
and Jensen's formula~\cite{sm-Jensen1899}, we obtain
\begin{align}
 \det B_\epsilon(\vartheta)
 &=(e^{i(\vartheta-\omega)-\epsilon}-z^{-1})
   (e^{i(\vartheta+\omega)-\epsilon}-z^{-1}), \label{eq:dual-complex-determinant-a}\\
 \mathcal J_z(\epsilon)
 &\equiv\frac12\int_0^{2\pi}
       \ln|\det B_\epsilon(\vartheta)|\,\frac{d\vartheta}{2\pi}
 =\max\{-\epsilon,-\ln|z|\}. \label{eq:dual-complex-determinant-b}
\end{align}
Since $\|\mathcal B_{L,\epsilon}\|^2
\ge|\det\mathcal B_{L,\epsilon}|$, we have
$\mathcal L_B(\epsilon)\ge\mathcal J_z(\epsilon)
>-\infty$.
The analyticity of $B$ in $\vartheta$ then implies
that $\mathcal L_B(\epsilon)$ is convex and
continuous in $\epsilon$~\cite[Sec.~1.2]{sm-Avila2014}.

\paragraph{Large imaginary shifts.}
Factoring out $e^{-\epsilon+i\vartheta}$ when $\epsilon\to-\infty$, we obtain the two limits
\begin{align}
 B_\epsilon(\vartheta)&\longrightarrow -z^{-1}C_0,
 &&\epsilon\to+\infty, \label{eq:dual-B-large-shifts-a}\\
 e^{\epsilon-i\vartheta}B_\epsilon(\vartheta)&\longrightarrow C_1,
 &&\epsilon\to-\infty. \label{eq:dual-B-large-shifts-b}
\end{align}
For a constant matrix $C$, Gelfand's formula~\cite[Eq.~(5.6.14)]{sm-HornJohnson} gives
$\lim_{L\to\infty}L^{-1}\ln\|C^L\|=\ln\rho(C)$.
By continuity of the Lyapunov exponents~\cite{sm-Avila2014},
Eqs.~\eqref{eq:dual-constant-rates-a}--\eqref{eq:dual-constant-rates-b}
and~\eqref{eq:dual-B-large-shifts-a}--\eqref{eq:dual-B-large-shifts-b} then give
\begin{align}
 \mathcal L_B(\epsilon)&=a-\ln|z|+o(1), &&\epsilon\to+\infty, \label{eq:dual-B-asymptotes-a}\\
 \mathcal L_B(\epsilon)&=b-\epsilon+o(1), &&\epsilon\to-\infty. \label{eq:dual-B-asymptotes-b}
\end{align}

\paragraph{Allowed slopes of $\mathcal L_B(\epsilon)$.}
We first use convexity to bound the right derivative
$\partial_+\mathcal L_B(\epsilon)$ with respect to $\epsilon$.
For any $h>0$, convexity gives
\begin{equation}
 \frac{\mathcal L_B(\epsilon)-\mathcal L_B(\epsilon-h)}{h}
 \le \partial_+\mathcal L_B(\epsilon)
 \le \frac{\mathcal L_B(\epsilon+h)-\mathcal L_B(\epsilon)}{h}.
\end{equation}
As $h\to\infty$, the two bounds tend to $-1$ and $0$,
respectively, by Eqs.~\eqref{eq:dual-B-asymptotes-a}--\eqref{eq:dual-B-asymptotes-b}. Hence
\begin{equation}
 -1\le \partial_+\mathcal L_B(\epsilon)\le 0.
 \label{eq:dual-slope-range}
\end{equation}

We next show that the slope is quantized.
To apply the quantization of acceleration in Avila's
global theory~\cite{sm-Avila2015,sm-Avila2014}, we normalize
$B$ to have determinant one.
Writing $\zeta=\vartheta+i\epsilon$, we see from
Eq.~\eqref{eq:dual-complex-determinant-a} that
$\det B(\zeta)$ can vanish only when $\epsilon=\ln|z|$.
For $\epsilon\ne\ln|z|$, we define
\begin{equation}
 \mathcal N(\zeta)=
 \begin{cases}
 \displaystyle z^{-1}\prod_{\eta=\pm1}
 (1-ze^{i(\zeta+\eta\omega)})^{1/2},
 &\epsilon>\ln|z|,\\[6pt]
 \displaystyle e^{i\zeta}\prod_{\eta=\pm1}
 (1-z^{-1}e^{-i(\zeta+\eta\omega)})^{1/2},
 &\epsilon<\ln|z|.
 \end{cases}
 \label{eq:dual-determinant-square-root}
\end{equation}
Squaring the two expressions gives
\begin{equation}
 \begin{aligned}
 \mathcal N^2(\zeta)
 &=
 \begin{cases}
 \displaystyle z^{-2}\prod_{\eta=\pm1}
 (1-ze^{i(\zeta+\eta\omega)}),
 &\epsilon>\ln|z|,\\[6pt]
 \displaystyle e^{2i\zeta}\prod_{\eta=\pm1}
 (1-z^{-1}e^{-i(\zeta+\eta\omega)}),
 &\epsilon<\ln|z|,
 \end{cases}\\[4pt]
 &=\prod_{\eta=\pm1}
 (e^{i(\zeta+\eta\omega)}-z^{-1})
 =\det B(\zeta).
 \end{aligned}
\end{equation}
The normalized matrix therefore satisfies
\begin{equation}
 \widehat B(\zeta)=\mathcal N(\zeta)^{-1}B(\zeta),
 \qquad \det\widehat B(\zeta)=1.
 \label{eq:dual-SL-normalization}
\end{equation}

As in Eqs.~\eqref{eq:dual-shifted-product-b}
and~\eqref{eq:dual-complex-phase-LE}, we define
\begin{align}
 \widehat{\mathcal B}_{L,\epsilon}(\vartheta_0)
 &=\widehat B(\vartheta_L+i\epsilon)\cdots\widehat B(\vartheta_1+i\epsilon), \label{eq:dual-hat-definition-a}\\
 \widehat{\mathcal L}(\epsilon)
 &\equiv\lim_{L\to\infty}\frac1L
 \int_0^{2\pi}\ln\|\widehat{\mathcal B}_{L,\epsilon}(\vartheta)\|
 \,\frac{d\vartheta}{2\pi}
 =\lim_{L\to\infty}\frac1L\ln\|\widehat{\mathcal B}_{L,\epsilon}(\vartheta_0)\|. \label{eq:dual-hat-definition-b}
\end{align}
For each fixed $\epsilon\ne\ln|z|$, the second equality
holds for almost every $\vartheta_0$ by the subadditive
ergodic theorem~\cite[Theorem~1.1]{sm-Ruelle1979}.

By Eq.~\eqref{eq:dual-SL-normalization}, each factor
$B(\vartheta_j+i\epsilon)$ contributes a scalar factor
$\mathcal N(\vartheta_j+i\epsilon)$ to the product. Thus
\begin{equation}
 \ln\|\mathcal B_{L,\epsilon}\|
 =\ln\|\widehat{\mathcal B}_{L,\epsilon}\|
 +\sum_{j=1}^{L}\ln|\mathcal N(\vartheta_0+j\omega+i\epsilon)|.
 \label{eq:dual-normalized-product}
\end{equation}
Since $\ln|\mathcal N(\vartheta+i\epsilon)|$ is continuous
in $\vartheta$ for $\epsilon\ne\ln|z|$, unique ergodicity
of the irrational rotation~\cite{sm-Walters1982} gives
\begin{equation}
 \begin{aligned}
 &\lim_{L\to\infty}\frac1L
 \sum_{j=1}^{L}\ln|\mathcal N(\vartheta_0+j\omega+i\epsilon)|\\
 &\quad=\int_0^{2\pi}\ln|\mathcal N(\vartheta+i\epsilon)|
 \,\frac{d\vartheta}{2\pi}\\
 &\quad=\frac12\int_0^{2\pi}\ln|\det B_\epsilon(\vartheta)|
 \,\frac{d\vartheta}{2\pi}
 =\mathcal J_z(\epsilon).
 \end{aligned}
\end{equation}
Dividing Eq.~\eqref{eq:dual-normalized-product} by $L$
and taking $L\to\infty$, we obtain
\begin{equation}
 \mathcal L_B(\epsilon)
 =\widehat{\mathcal L}(\epsilon)+\mathcal J_z(\epsilon),
 \qquad \epsilon\ne\ln|z|.
 \label{eq:dual-normalized-LE}
\end{equation}

Taking the right derivative yields
$\partial_+\mathcal L_B(\epsilon) =\partial_+\widehat{\mathcal L}(\epsilon) +\partial_+\mathcal J_z(\epsilon)$.
For each fixed $\epsilon\ne\ln|z|$,
$\widehat B(\vartheta+i\epsilon)$ is analytic in
$\vartheta$ and takes values in $\mathrm{SL}(2,\mathbb C)$.
In the period-one convention, shifting the phase
$\vartheta/(2\pi)$ by $it$ increases $\epsilon$ by $2\pi t$.
The quantization of acceleration~\cite[Eq.~(1.4) and Theorem~1.4]{sm-Avila2014}
therefore gives
\begin{equation}
 \lim_{t\to0^+}
 \frac{\widehat{\mathcal L}(\epsilon+2\pi t)
       -\widehat{\mathcal L}(\epsilon)}{2\pi t}
 =\partial_+\widehat{\mathcal L}(\epsilon)\in\mathbb Z.
\end{equation}
From Eq.~\eqref{eq:dual-complex-determinant-b},
$\mathcal J_z(\epsilon)=\max\{-\epsilon,-\ln|z|\}$, so
$\partial_+\mathcal J_z(\epsilon)$ equals $-1$ for $\epsilon<\ln|z|$ and $0$ for $\epsilon>\ln|z|$.
Both contributions to $\partial_+\mathcal L_B(\epsilon)$
are integers. Together with Eq.~\eqref{eq:dual-slope-range},
this gives
\begin{equation}
 \partial_+\mathcal L_B(\epsilon)
 \in[-1,0]\cap\mathbb Z=\{-1,0\},
 \qquad \epsilon\ne\ln|z|.
 \label{eq:dual-slope-bounds}
\end{equation}

Since $\mathcal L_B$ is convex, its right derivative
is nondecreasing. The two asymptotes in
Eqs.~\eqref{eq:dual-B-asymptotes-a}--\eqref{eq:dual-B-asymptotes-b} require both slopes
to occur. The slope therefore changes only once,
from $-1$ to $0$, at some $\epsilon_c$.
We can thus write
$\mathcal L_B(\epsilon)=-\epsilon+c_-$ below $\epsilon_c$ and
$\mathcal L_B(\epsilon)=c_+$ above it.
Equations~\eqref{eq:dual-B-asymptotes-a}--\eqref{eq:dual-B-asymptotes-b} fix the two constants,
\begin{gather}
 c_-=\lim_{\epsilon\to-\infty}[\mathcal L_B(\epsilon)+\epsilon]=b, \label{eq:asymptote-constants-a}\\
 c_+=\lim_{\epsilon\to+\infty}\mathcal L_B(\epsilon)=a-\ln|z|. \label{eq:asymptote-constants-b}
\end{gather}
Since $\mathcal L_B(\epsilon)$ is continuous
for all $\epsilon\in\mathbb R$, the two linear
expressions must coincide at $\epsilon_c$, giving
$b-\epsilon_c=a-\ln|z|, \; \epsilon_c=b-a+\ln|z|$.
Hence
\begin{equation}
 \mathcal L_B(\epsilon)=\max\{b-\epsilon,a-\ln|z|\},
 \qquad \epsilon\in\mathbb R.
 \label{eq:dual-B-exact-LE}
\end{equation}

\paragraph{Dual LE at $\epsilon=0$.}
Setting $\epsilon=0$ in
Eq.~\eqref{eq:dual-B-exact-LE} gives
$\mathcal L_B(0)=\max\{b,a-\ln|z|\}$.
Substituting this result into
Eq.~\eqref{eq:dual-LE-relation}, we obtain
\begin{equation}
 \widetilde\gamma(E;z)
 =\max\{b,a-\ln|z|\}
 -\max\{0,-\ln|z|\}.
 \label{eq:dual-LE-z}
\end{equation}

\subsection{Choice of \texorpdfstring{$z$}{z}}

We now determine the sign of $\ln|z|$ from the
periodic boundary condition.
Equations~\eqref{eq:periodic} and~\eqref{eq:free-rates-SM}
give
\begin{equation}
 \begin{aligned}
 \ln|z|
 &=\frac1L\sum_{n=1}^L h_E(x_n)\\
 &=\frac1L\sum_{n=1}^L
 \ln\left|\frac{E-q_n}{E-1-q_n}\right|,
 \qquad |\ln|z||=k.
 \end{aligned}
 \label{eq:sm-z-sums}
\end{equation}
By Eq.~\eqref{eq:h-integral}, $\int_0^1 h_E(x)\,dx=a-b$.
Here we take $L\to\infty$ along a convergent sequence of
periodic eigenenergies. Since $E$ varies with $L$, the site
average in Eq.~\eqref{eq:sm-z-sums} may differ from this
integral even in the thermodynamic limit. For example, a single site with
$|E-q_n|=e^{-cL}$, where $c>0$, contributes $-c+o(1)$
to the site average of $h_E$.

We therefore consider the two logarithms separately.
For $j=0,1$, exclude small fixed neighborhoods of the
singularities of $\ln|E-j-V\cos(2\pi x)|$ at the limiting energy.
On the remaining intervals, the logarithm converges uniformly
in $x$, so the sum over the corresponding sites divided by $L$
converges to the integral over these intervals~\cite{sm-Walters1982}.

Inside sufficiently small neighborhoods, the logarithm is
negative for all sufficiently large $L$. Omitting these sites
thus gives an upper bound on the sum. The omitted integral
vanishes as the neighborhoods shrink because the logarithmic
singularities are integrable. Taking $L\to\infty$ first and
then shrinking the neighborhoods, we obtain from
Eq.~\eqref{eq:log-integral}
\begin{equation}
 \frac1L\sum_{n=1}^L\ln|E-j-q_n|
 \le \ln(V/2)+\chi_V(E-j)+o(1),
 \qquad j=0,1.
 \label{eq:log-average-bound}
\end{equation}
If the limiting value of $E-j$ lies outside $[-V,V]$,
the logarithm converges uniformly over the full period,
and equality holds up to $o(1)$.

We distinguish three cases according to the limiting values
of $a$ and $b$.

\paragraph{(i) $a>b$.}
Since $a>0$, the numerator $E-q_n$ in
Eq.~\eqref{eq:sm-z-sums} stays bounded away from zero.
Using equality in Eq.~\eqref{eq:log-average-bound} for $j=0$
and the upper bound for $j=1$, we obtain
\begin{equation}
 \ln|z|\ge [\ln(V/2)+a]-[\ln(V/2)+b]+o(1)
 =a-b+o(1)>0.
 \label{eq:sm-z-positive}
\end{equation}
Thus $\ln|z|=k$ for sufficiently large $L$.

\paragraph{(ii) $a<b$.}
Since $b>0$, the denominator $E-1-q_n$ stays bounded away from zero. Using the upper bound for $j=0$ and equality
for $j=1$, we obtain
\begin{equation}
 \ln|z|\le [\ln(V/2)+a]-[\ln(V/2)+b]+o(1)
 =a-b+o(1)<0.
 \label{eq:sm-z-negative}
\end{equation}
Thus $\ln|z|=-k$ for sufficiently large $L$.

\paragraph{(iii) $a=b$.}
For either sign of $\ln|z|$, Eqs.~\eqref{eq:LE}
and~\eqref{eq:dual-LE-z} give $\gamma(E)=k$ and
$\widetilde\gamma(E)=a$ in the thermodynamic limit.

Combining all three cases, the LEs of the
original and dual models in the thermodynamic
limit are respectively given by
\begin{align}
 \gamma(E)
 &=\bigl|k-|a-b|\bigr|, \label{eq:dual-LE-a}\\
 \widetilde\gamma(E)
 &=\max\{\min(a,b),\max(a,b)-k\}. \label{eq:dual-LE-b}
\end{align}

\subsection{Phase boundaries in Figure~2 of the main text}
\begingroup
\setlength{\abovedisplayskip}{6pt plus 1pt minus 2pt}
\setlength{\belowdisplayskip}{6pt plus 1pt minus 2pt}
\setlength{\belowdisplayshortskip}{4pt plus 1pt minus 1pt}
Recall that
\begin{equation}
 \begin{aligned}
 a=\chi_V(E),\qquad
 b=\chi_V(E-1),\qquad
 k=\chi_2(E),\qquad
 \chi_t(E)=
 \left|\operatorname{Re}\operatorname{arccosh}(E/t)\right|,
 \qquad t>0.
 \end{aligned}
 \label{eq:boundary-abk-definitions}
\end{equation}

Since an exponentially localized state is
extended in the dual space, we exclude the
case where both LEs are positive.
According to Eqs.~\eqref{eq:dual-LE-a}--\eqref{eq:dual-LE-b}, the remaining
three cases in Fig.~2(a) of the main text are
given by
\begin{equation}
 \begin{array}{c|l}
 (\gamma,\widetilde\gamma)&\text{Condition}\\ \hline
 (0,0)&\min(a,b)=0,\quad k=\max(a,b),\\[2pt]
 (0,+)&a,b>0,\quad k=|a-b|,\\[2pt]
 (+,0)&\min(a,b)=0,\quad k>\max(a,b).
 \end{array}
 \label{eq:real-four-LE-cases}
\end{equation}
Here $+$ denotes a positive LE.

To determine the corresponding phase boundaries,
we first consider real $E$, for which
\begin{align}
 a&=
 \begin{cases}
 \operatorname{arccosh}(|E|/V),&|E|>V,\\
 0,&|E|\le V,
 \end{cases} \label{eq:boundary-real-abk-a}\\
 b&=
 \begin{cases}
 \operatorname{arccosh}(|E-1|/V),&|E-1|>V,\\
 0,&|E-1|\le V,
 \end{cases} \label{eq:boundary-real-abk-b}\\
 k&=
 \begin{cases}
 \operatorname{arccosh}(|E|/2),&|E|>2,\\
 0,&|E|\le2.
 \end{cases} \label{eq:boundary-real-abk-c}
\end{align}

Figure~\ref{figS1} shows how the spectrum evolves with $V$.
The two complex arcs meet at $E=1/2$ in panel (a).
In panel (b), the yellow interval extends beyond both inner contacts.
Only the lower arc remains in panels (c) and (d), and the limiting spectrum is real in panel (e).
The colored bars show how these spectra project onto the real axis in Fig.~2(a) of the main text.
\begin{figure}[!ht]
 \centering
 \includegraphics[width=.98\textwidth]{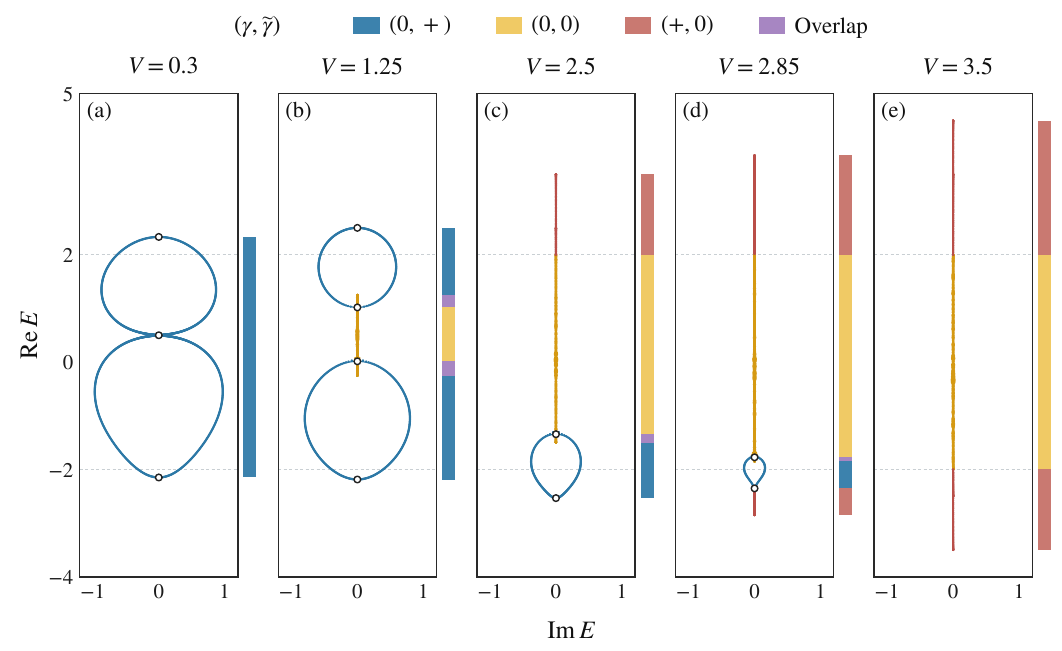}
 \caption{Eigenspectra of the three-orbital chain in the complex plane for (a) $V=0.3$, (b) $1.25$, (c) $2.5$, (d) $2.85$, and (e) $3.5$.
 We take $L=512$ and $\theta=0.173$ under PBC. Solid lines show the spectra in the thermodynamic limit.
 The colors follow Fig.~2(a) of the main text.
 White dots in (a)--(d) mark the intersections of the complex arcs with the real axis. Horizontal dashed lines indicate $\operatorname{Re}E=\pm2$.
 The bar to the right of each panel shows the projection of the limiting spectrum onto the real axis. Purple indicates the overlap of the projected arcs with $I_V$.}
 \label{figS1}
\end{figure}

\paragraph{Boundaries of the red regions.}
The red real-energy regions have $(\gamma,\widetilde\gamma)=(+,0)$. Equation~\eqref{eq:real-four-LE-cases} requires
\begin{equation}
 \min(a,b)=0,\qquad k>\max(a,b)\ge0.
 \label{eq:red-region-conditions}
\end{equation}
Using the definitions of $a$, $b$, and $k$
and the monotonicity of $\operatorname{arccosh}$,
Eq.~\eqref{eq:red-region-conditions} is equivalent to
\begin{equation}
 \begin{aligned}
 &\min\{|E|,|E-1|\}\leq V,\\
 &\frac{|E|}{2}>
 \max\left\{1,\frac{|E|}{V},
 \frac{|E-1|}{V}\right\}.
 \end{aligned}
\end{equation}
Solving these inequalities for positive and
negative energies, we obtain
\begin{align}
 R_V^+&=\begin{cases}
 (2,V+1],&V>2,\\
 \varnothing,&V\le2,
 \end{cases} \label{eq:V2-a}\\
 R_V^-&=\begin{cases}
 [-V,-2/(V-2)),&1+\sqrt3<V<3,\\
 [-V,-2),&V\ge3,\\
 \varnothing,&V\le1+\sqrt3.
 \end{cases} \label{eq:V2-b}
\end{align}
The positive interval $R_V^+$ extends from $E=2$ to $E=V+1$ [Fig.~\ref{figS1}(c)--(e)].
The negative interval $R_V^-$ starts at $E=-V$. In Fig.~\ref{figS1}(d), the lower arc meets its inner edge at $E=-2/(V-2)$.
For $V\ge3$, this edge lies at $E=-2$ [Fig.~\ref{figS1}(e)].

\paragraph{The yellow interval and critical $(0,0)$ boundaries.}
For real energies, the condition that both LEs vanish is
\begin{equation}
 \min(a,b)=0,\qquad k=\max(a,b).
 \label{eq:real-zero-LE-conditions}
\end{equation}
Similarly, Eq.~\eqref{eq:real-zero-LE-conditions}
is equivalent to
\begin{equation}
 \begin{aligned}
 &\min\{|E|,|E-1|\}\leq V,\\
 &\max\left\{1,\frac{|E|}{2}\right\}
 =\max\left\{1,\frac{|E|}{V},
 \frac{|E-1|}{V}\right\}.
 \end{aligned}
\end{equation}
For $|E|\leq2$, solving these conditions gives
the yellow interval and its boundaries.
The interior of this interval is
\begin{equation}
 I_V=(-V,V)\cap(1-V,1+V)\cap(-2,2)
 =\bigl(\max\{1-V,-2\},\min\{V,2\}\bigr).
 \label{eq:overlap-boundaries}
\end{equation}
The endpoints of $I_V$ bound the yellow region
in Fig.~\ref{figS1}(b)--(e).
At finite $L$, eigenenergies in this interval
can have small imaginary parts.

For $|E|>2$, solving the same conditions gives
two additional critical boundaries,
\begin{align}
 &2<E\leq3,\qquad V=2,
 \label{eq:positive-critical-zero-LE-set}\\
 &E=-\frac{2}{V-2},\qquad
 1+\sqrt{3}\leq V<3.
 \label{eq:negative-critical-zero-LE-set}
\end{align}
These critical solutions will reappear in the
real-axis limits of the complex arcs below.

\paragraph{Inner and outer boundaries of the blue projections.}
For nonreal $E$, $a$, $b$, and $k$ are all
strictly positive according to
Eq.~\eqref{eq:boundary-abk-definitions}.
It follows from Eq.~\eqref{eq:real-four-LE-cases}
that only $(\gamma,\widetilde\gamma)=(0,+)$
is allowed on the spectrum.
Therefore, the complex spectral arcs satisfy
$k=|a-b|$,
or explicitly,
\begin{equation}
 \left|\operatorname{Re}\operatorname{arccosh}(E/2)\right|
 =\left|
 \left|\operatorname{Re}\operatorname{arccosh}(E/V)\right|
 -\left|\operatorname{Re}\operatorname{arccosh}[(E-1)/V]\right|
 \right|.
 \label{eq:complex-arc-condition}
\end{equation}
The white dots in Fig.~\ref{figS1}(a)--(d) mark the inner and outer endpoints of the projected arcs, denoted by $E_{\rm in}^{\pm}$ and $E_{\rm out}^{\pm}$, respectively.
The symbols $-$ and $+$ refer to the lower and upper arcs, respectively.
For example, in Fig.~\ref{figS1}(d) the lower arc spans the gap between $R_V^-$ and $I_V$ on the real axis, and its projection extends into $I_V$.

For inner contacts with real energy $|E|<2$, $k=0$ and the contact condition is $a=b$. For $0<V<1/2$, this solution satisfies $a=b>0$,
giving $E_{\rm in}^-=E_{\rm in}^+=1/2$.
At $V=1/2$, the two inner endpoints still
coincide at $E=1/2$, where $a=b=0$.
For $V>1/2$, the condition $a=b>0$ can no
longer be satisfied, so that $a=b=0$ is required. Together with $k=0$, this places the inner
endpoints within $I_V$.

To locate the contacts inside $I_V$ for $V>1/2$, we write $E=x+iy$. As $y\to0$, we obtain
\begin{align}
 a&=\frac{|y|}{\sqrt{V^2-x^2}}+O(|y|^3), \label{eq:inner-contact-small-y-a}\\
 b&=\frac{|y|}{\sqrt{V^2-(x-1)^2}}+O(|y|^3), \label{eq:inner-contact-small-y-b}\\
 k&=\frac{|y|}{\sqrt{4-x^2}}+O(|y|^3). \label{eq:inner-contact-small-y-c}
\end{align}
Substituting these expressions into $k=|a-b|$, dividing by $|y|$, and taking the limit gives
\begin{equation}
 \frac1{\sqrt{4-x^2}}
 =
 \left|
 \frac1{\sqrt{V^2-x^2}}
 -\frac1{\sqrt{V^2-(x-1)^2}}
 \right|,
 \qquad x\in I_V.
 \label{eq:arc-projection-inner-boundary}
\end{equation}
The solutions of Eq.~\eqref{eq:arc-projection-inner-boundary}
within $I_V$ give the inner endpoints
$E_{\rm in}^{\pm}$ of the projected arcs,
which determine the inner boundaries of the
purple regions in Fig.~2(a) of the main text.

For the outer endpoints, we have $|E|>2$.
Taking the real-energy limit of
Eq.~\eqref{eq:complex-arc-condition} gives
\begin{equation}
 \begin{aligned}
 \operatorname{arccosh}(|E|/2)
 ={}&\Bigl|\operatorname{arccosh}
 \left(\max\{1,|E|/V\}\right)
 -\operatorname{arccosh}
 \left(\max\{1,|E-1|/V\}\right)\Bigr|.
 \end{aligned}
 \label{eq:outer-contact-real-unified}
\end{equation}

The positive and negative roots of Eq.~\eqref{eq:outer-contact-real-unified}
give the outer endpoints of the upper and lower arcs, respectively.
We have $E_{\rm out}^+(V)>2$ for $0<V<2$ and $E_{\rm out}^-(V)<-2$ for $0<V<3$.

In particular, for $1+\sqrt{3}\le V<3$,
the lower outer endpoint coincides with
the inner boundary of $R_V^-$.
According to Eq.~\eqref{eq:negative-critical-zero-LE-set},
we have
$E_{\rm out}^-(V)=-\frac{2}{V-2}$.

The resulting closed blue projections are
\begin{align}
 \Pi_V^-&=[E_{\rm out}^-,E_{\rm in}^-],&&0<V<3, \label{eq:arc-projection-intervals-a}\\
 \Pi_V^+&=[E_{\rm in}^+,E_{\rm out}^+],&&0<V<2. \label{eq:arc-projection-intervals-b}
\end{align}
The purple regions in Fig.~\ref{figS2} correspond to $I_V\cap(\Pi_V^-\cup\Pi_V^+)$.
Both arcs contribute to this overlap in Fig.~\ref{figS1}(b), whereas only the lower arc contributes in Fig.~\ref{figS1}(c) and (d).
\begin{figure}[!ht]
 \centering
 \includegraphics[width=.97\textwidth]{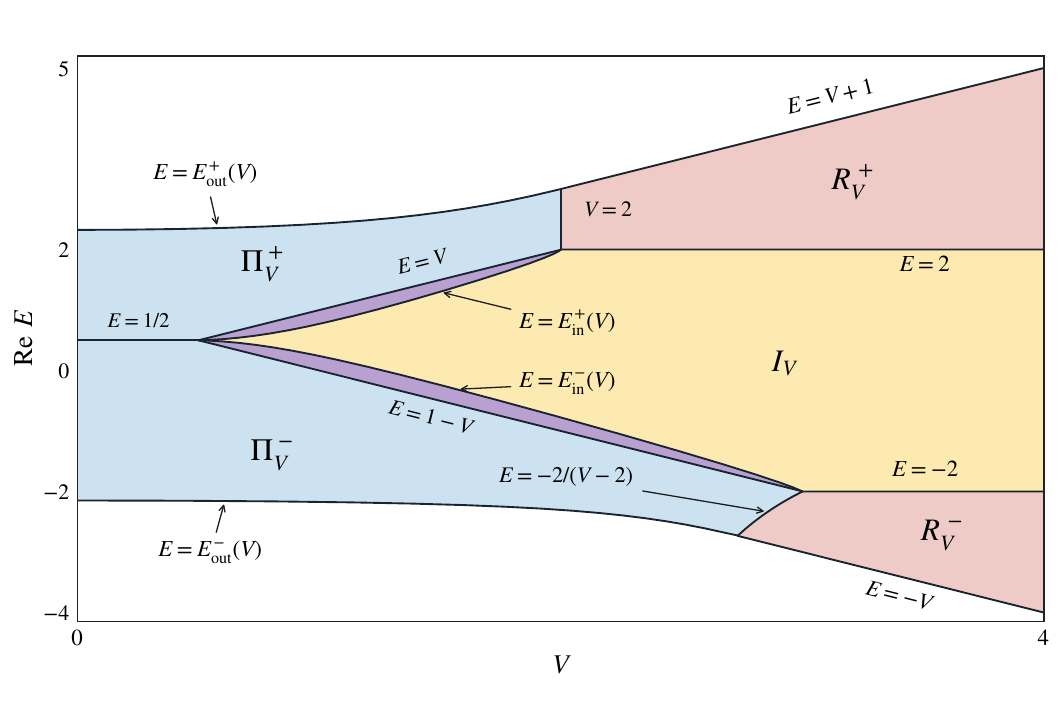}
 \caption{Analytical boundaries of the localization phase diagram in Fig.~2(a) of the main text.
 Red and yellow indicate the real energy intervals $R_V^\pm$ and $I_V$, respectively.
 Blue indicates the projections $\Pi_V^\pm$ of the complex arcs onto the real axis, and purple indicates their overlap with $I_V$.
 The inner and outer endpoints of each projection are labeled $E_{\rm in}^\pm$ and $E_{\rm out}^\pm$, respectively.
 The line $E=1/2$ separates the two projections for $0<V\le1/2$.}
 \label{figS2}
\end{figure}
\FloatBarrier

\section{Distance from \texorpdfstring{$E_m$}{Em} to the nearest eigenenergy}
\label{sec:nearest}
At finite $L$, $E_m$ need not be an eigenenergy of the periodic chain. Let $E_{m,L}$ be the eigenenergy closest to $E_m$ for fixed $V$ and $m\ne0$. We take $E_m$ inside $I_V$, so for some $\eta>0$ independent of $L$,
\begin{equation}
 \min\{V-|E_m|,\ V-|E_m-1|,\ 2-|E_m|\}\ge\eta .
 \label{eq:bulk-margin}
\end{equation}
If $E_m$ is away from the inner arc contacts
[Eq.~\eqref{eq:arc-projection-inner-boundary}]
(as is always the case for algebraic $V$, see Sec.~S7C),
we show below that
\begin{equation}
 \delta_L=|E_{m,L}-E_m|\le L^{-1+o(1)}.
 \label{eq:nearest-root}
\end{equation}
Figure~3(a) of the main text shows an approximate $1/L$ scaling for $m=-1$. The upper bound above suffices to prove localization in Sec.~\ref{sec:actual-K}.

\subsection{Characteristic polynomial and the mean-value property}
To prove Eq.~\eqref{eq:nearest-root}, we first eliminate $z$ from Eq.~\eqref{eq:periodic} to obtain the characteristic polynomial of the three-orbital model. Define
$P_L(E)=\prod_{n=1}^{L}(E-q_n),\; Q_L(E)=\prod_{n=1}^{L}(E-q_n-1)$.
The Chebyshev polynomial of the first kind, defined by $T_L(\cos u)=\cos(Lu)$, satisfies~\cite[Eq.~(18.5.1)]{sm-NISTDLMF}
\begin{equation}
 2T_L(E/2)=z^L+z^{-L}
 =\left(\frac{E+\sqrt{E^2-4}}{2}\right)^L+\left(\frac{E-\sqrt{E^2-4}}{2}\right)^L.
 \label{eq:chebyshev-definition-SM}
\end{equation}
The periodic condition in Eq.~\eqref{eq:periodic} can be written as $z^L=P_L/Q_L$, and it gives
$2T_L(E/2)=P_L/Q_L+Q_L/P_L$.
Multiplying by $P_LQ_L$ gives the equation $\mathcal D_L(E)=0$, where
\begin{equation}
 \mathcal D_L(E)
 =2T_L(E/2)P_L(E)Q_L(E)-P_L(E)^2-Q_L(E)^2.
 \label{eq:characteristic-SM}
\end{equation}
Since $q_i\ne q_j+1$, which means $P_L$ and $Q_L$ have no common zero,
Eq.~\eqref{eq:characteristic-SM} is equivalent
to the periodic condition in Eq.~\eqref{eq:periodic}.

Fix $0<\epsilon<1$ and set $R=L^{-1+\epsilon}$.
Suppose that $\delta_L=|E_{m,L}-E_m|\ge R$, so that $\mathcal D_L$ has no zero in the disk $|E-E_m|<R$.
Then $\ln|\mathcal D_L(E)|$ is harmonic in this disk, as is
$v_L(E)=\ln|\mathcal D_L(E)|-2L\ln(V/2)$.
By the mean-value property of harmonic functions~\cite[Theorem~1.4]{sm-Axler2001},
the value of $v_L$ at the center $E_m$ equals its average on the circle of radius $R/2$,
\begin{equation}
 v_L(E_m)=\frac{1}{2\pi}\int_0^{2\pi}v_L(E(t))\,dt,
 \qquad E(t)=E_m+\frac{R}{2}e^{it}.
 \label{eq:harmonic-mean}
\end{equation}
We show that the value at the center is bounded above by $B\ln^2 L$,
while the circular average is bounded below by $cLR=cL^\epsilon$
for some $c>0$. Since $\ln^2 L=o(L^\epsilon)$, these bounds
contradict Eq.~\eqref{eq:harmonic-mean} for sufficiently large $L$.

\subsection{Bounds at the center and on the circle}
\paragraph{Estimates for $P_L$ and $Q_L$.}
We first estimate the two products in Eq.~\eqref{eq:characteristic-SM}
for $E=x+iy$ near $E_m$.
For the golden mean frequency, the Denjoy--Koksma inequality gives~\cite[p.~73, Theorem~3.1]{sm-Herman1979}\cite[Sec.~1.2, Eq.~(4)]{sm-Fruehwirth2023}
\begin{equation}
 \left|\sum_{n=1}^L g(x_n)-L\int_0^1 g(t)\,dt\right|
 \le C\,\operatorname{Var}(g)\ln L,
 \label{eq:DK}
\end{equation}
where $g$ is a continuously differentiable periodic function with $g(x+1)=g(x)$, and $\operatorname{Var}(g)=\int_0^1|g'(x)|\,dx$
denotes the total variation of $g$ over one period.

For $E=x+iy$ with $|y|\ge L^{-1}$, we take
$g(t)=\ln|E-V\cos(2\pi t)|$, so that $\ln|P_L(E)|=\sum_{n=1}^L g(x_n)$.
Using Eqs.~\eqref{eq:DK} and~\eqref{eq:log-integral} and substituting $u=V\cos(2\pi t)$, we obtain
\begin{equation}
 \begin{aligned}
 \left|\ln|P_L(E)|-L[\ln(V/2)+a]\right|
 &\le C\ln L\int_0^1\left|\frac{d}{dt}\ln|E-V\cos(2\pi t)|\right|dt\\
 &=2C\ln L\int_{-V}^{V}\frac{|x-u|}{(x-u)^2+y^2}\,du\\
 &\le 2C\ln L\ln\left(1+\frac{4V^2}{y^2}\right)=O(\ln^2 L),
 \end{aligned}
 \label{eq:product-variation-estimate}
\end{equation}
where $|x|<V$ by Eq.~\eqref{eq:bulk-margin}.
The same calculation applies to $Q_L(E)$
upon replacing $E$ by $E-1$. Thus
\begin{align}
 \ln|P_L(E)|&=L[\ln(V/2)+a]+O(\ln^2 L), \label{eq:sm-products-a}\\
 \ln|Q_L(E)|&=L[\ln(V/2)+b]+O(\ln^2 L). \label{eq:sm-products-b}
\end{align}

\paragraph{Upper bound at the center.}
For $|y|<L^{-1}$, since
$|E-q_n-j|=\sqrt{(x-q_n-j)^2+y^2}$
increases with $|y|$ for $j=0,1$,
we have
$|P_L(x+iy)|\le |P_L(x+i/L)|,\; |Q_L(x+iy)|\le |Q_L(x+i/L)|$. At $x+i/L$,
$a,b=O(L^{-1})$ by Eqs.~\eqref{eq:inner-contact-small-y-a}--\eqref{eq:inner-contact-small-y-b}.
Thus Eqs.~\eqref{eq:sm-products-a}--\eqref{eq:sm-products-b} give, throughout the disk,
\begin{equation}
 \ln\max\{|P_L(E)|,|Q_L(E)|\}
 \le L\ln(V/2)+C L|y|+C'\ln^2 L .
 \label{eq:nearest-product-upper}
\end{equation}
Using $2T_L(E/2)=z^L+z^{-L}$ with
$E=z+z^{-1}$ and $|\ln|z||=k$, the triangle
and reverse triangle inequalities give
\begin{equation}
 e^{Lk}-e^{-Lk}
 \le |2T_L(E/2)|
 \le e^{Lk}+e^{-Lk}
 \le 2e^{Lk}.
 \label{eq:chebyshev-bounds}
\end{equation}
By Eq.~\eqref{eq:characteristic-SM}, we have
\begin{equation}
 \begin{aligned}
 |\mathcal D_L(E)|
 &\le 2e^{Lk}|P_LQ_L|+|P_L|^2+|Q_L|^2\\
 &\le 4e^{Lk}\max\{|P_L|^2,|Q_L|^2\}.
 \end{aligned}
\end{equation}
Since $k=O(|y|)$ by
Eq.~\eqref{eq:inner-contact-small-y-c},
taking logarithms and using
Eq.~\eqref{eq:nearest-product-upper} gives
\begin{gather}
 v_L(x+iy)\le A L|y|+B\ln^2 L, \label{eq:bulk-upper-a}\\
 v_L(E_m)\le B\ln^2 L . \label{eq:bulk-upper-b}
\end{gather}

\paragraph{Lower bound on the circle.}
We now derive a lower bound on $v_L(E)$ along
the circle of radius $R/2$ centered at $E_m$
in Eq.~\eqref{eq:harmonic-mean}.
We consider two cases according to the magnitude
of $y=\operatorname{Im}E$.
Away from the real axis, one of the three terms
in $\mathcal D_L$ dominates the other two,
giving a positive lower bound on $v_L$.
Near the real axis, these terms may cancel,
and we use Harnack's inequality to obtain
a lower bound.

\textit{(i) $|y|\ge L^{-1+\epsilon/2}$.}
In this case,
$L|y|\ge L^{\epsilon/2}\gg\ln^2 L$.
By Eq.~\eqref{eq:inner-contact-small-y-c},
$Lk\ge cL|y|\ge cL^{\epsilon/2}\to\infty$.
Dividing Eq.~\eqref{eq:chebyshev-bounds}
by $e^{Lk}$ gives
$1-e^{-2Lk}\le |2T_L(E/2)|/e^{Lk}\le 1+e^{-2Lk}$.
Taking logarithms, we obtain
\begin{equation}
 \ln|2T_L(E/2)|=Lk+o(1).
 \label{eq:chebyshev-log}
\end{equation}
Combining Eqs.~\eqref{eq:sm-products-a}--\eqref{eq:sm-products-b}
and~\eqref{eq:chebyshev-log}, we find
\begin{equation}
 \begin{aligned}
 \ln\frac{|2T_L(E/2)P_LQ_L|}{\max\{|P_L|^2,|Q_L|^2\}}
 &=\ln|2T_L(E/2)|-\bigl|\ln|P_L/Q_L|\bigr|\\
 &=L(k-|a-b|)+O(\ln^2 L).
 \end{aligned}
 \label{eq:sm-polynomial-terms}
\end{equation}
By Eqs.~\eqref{eq:inner-contact-small-y-a}--\eqref{eq:inner-contact-small-y-c},
\begin{equation}
 k-|a-b|=|y|d_V(x)+O(|y|^3),\qquad
 d_V(x)=\frac1{\sqrt{4-x^2}}-
 \left|\frac1{\sqrt{V^2-x^2}}-\frac1{\sqrt{V^2-(x-1)^2}}\right|.
 \label{eq:gap}
\end{equation}
Since $E_m$ is away from the inner contacts,
$d_V(E_m)\ne0$ by
Eq.~\eqref{eq:arc-projection-inner-boundary}.
By continuity, Eq.~\eqref{eq:gap} gives
$\bigl|k-|a-b|\bigr|\ge c_0|y|$
for some $c_0>0$ in a sufficiently small
neighborhood of $E_m$.
We now compare the magnitudes of the three
terms in $\mathcal D_L$.

For $d_V(x)>0$, we have $k-|a-b|\ge c_0|y|$.
Since $L|y|\gg\ln^2 L$, Eq.~\eqref{eq:sm-polynomial-terms} gives
\begin{equation}
 \ln\frac{|2T_L(E/2)P_LQ_L|}{\max\{|P_L|^2,|Q_L|^2\}}
 \ge c_0L|y|-O(\ln^2 L)\to+\infty.
\end{equation}
Thus, for sufficiently large $L$,
\begin{equation}
 |\mathcal D_L|\ge |2T_L(E/2)P_LQ_L|-|P_L|^2-|Q_L|^2
 \ge \tfrac12|2T_L(E/2)P_LQ_L|.
\end{equation}

For $d_V(x)<0$, we have $|a-b|-k\ge c_0|y|$.
Equations~\eqref{eq:sm-polynomial-terms} and~\eqref{eq:sm-products-a}--\eqref{eq:sm-products-b} give, respectively,
\begin{align}
 \ln\frac{\max\{|P_L|^2,|Q_L|^2\}}{|2T_L(E/2)P_LQ_L|}
 &\ge c_0L|y|-O(\ln^2 L)\to+\infty, \label{eq:square-dominance-a}\\
 \ln\frac{\max\{|P_L|^2,|Q_L|^2\}}{\min\{|P_L|^2,|Q_L|^2\}}
 &=2L|a-b|+O(\ln^2 L)\ge 2c_0L|y|-O(\ln^2 L)\to+\infty. \label{eq:square-dominance-b}
\end{align}
Hence the larger of $|P_L|^2$ and $|Q_L|^2$ dominates the other two terms, giving
\begin{equation}
 |\mathcal D_L|\ge\tfrac12\max\{|P_L|^2,|Q_L|^2\}
 \ge\tfrac12|2T_L(E/2)P_LQ_L|.
\end{equation}
In both cases, using
Eqs.~\eqref{eq:sm-products-a}--\eqref{eq:sm-products-b}
and~\eqref{eq:chebyshev-log}, we obtain
\begin{equation}
 v_L(x+iy)\ge L(a+b+k)-C\ln^2 L\ge c_1L|y|,
 \qquad |y|\ge L^{-1+\epsilon/2},
 \label{eq:polynomial-bounds}
\end{equation}
where $c_1>0$.

\textit{(ii) $|y|<L^{-1+\epsilon/2}$.}
By Eq.~\eqref{eq:bulk-upper-a}, we have
$v_L(E)<CLR$ throughout the disk $|E-E_m|<R$
for a sufficiently large constant $C$.
Hence
$U(E)=CLR-v_L(E)$
is a positive harmonic function in this disk.
Harnack's inequality~\cite[Theorem~3.4]{sm-Axler2001} gives
\begin{equation}
 \frac{1}{3}U(E_m)\le U(E)\le 3U(E_m),
 \qquad |E-E_m|\le R/2 .
 \label{eq:sm-harnack-comparison}
\end{equation}
Take $E_0=E_m+iR/2$. Since $R/2\ge L^{-1+\epsilon/2}$ for sufficiently large $L$,
Eq.~\eqref{eq:polynomial-bounds} gives $v_L(E_0)>0$ and hence $U(E_0)<CLR$.
Applying the lower bound in Eq.~\eqref{eq:sm-harnack-comparison} at $E_0$
and the upper bound at $E$, we obtain
\begin{equation}
 U(E)\le 3U(E_m)\le 9U(E_0)<9CLR,
 \qquad |E-E_m|\le R/2 .
 \label{eq:sm-harnack-chain}
\end{equation}
It follows that
\begin{equation}
 v_L(E)\ge -8CLR,\qquad |E-E_m|\le R/2.
 \label{eq:sm-harnack}
\end{equation}

\paragraph{Lower bound on the circular average.}
On the circle in Eq.~\eqref{eq:harmonic-mean},
$|y|=(R/2)|\sin t|$.
Combining Eqs.~\eqref{eq:polynomial-bounds}
and~\eqref{eq:sm-harnack}, we obtain
\begin{equation}
 v_L(E(t))\ge
 \begin{cases}
 \dfrac{c_1LR}{2}|\sin t|,
 &|\sin t|\ge 2L^{-\epsilon/2},\\[4pt]
 -8CLR,
 &|\sin t|<2L^{-\epsilon/2}.
 \end{cases}
 \label{eq:nearest-circle-lower}
\end{equation}
The second case corresponds to two short arcs
near the real axis with a total angular length
of $O(L^{-\epsilon/2})$.
Their contribution reduces the lower bound
on the circular average by at most
$O(LR\,L^{-\epsilon/2})=O(L^{\epsilon/2})$.
Using $\int_0^{2\pi}|\sin t|\,dt=4$, we obtain
\begin{equation}
 \frac{1}{2\pi}\int_0^{2\pi}v_L(E(t))\,dt
 \ge \frac{c_1}{\pi}L^\epsilon-C''L^{\epsilon/2}
 \ge \frac{c_1}{2\pi}L^\epsilon
 \label{eq:sm-mean-value}
\end{equation}
for sufficiently large $L$. By Eqs.~\eqref{eq:harmonic-mean}
and~\eqref{eq:bulk-upper-b}, this would imply
$B\ln^2 L\ge c_1L^\epsilon/(2\pi)$, which is impossible
as $L\to\infty$. Thus $\mathcal D_L$ has a zero within
$L^{-1+\epsilon}$ of $E_m$, which means $\delta_L\le L^{-1+\epsilon}$. Since $\epsilon$ can be arbitrarily
small, this proves Eq.~\eqref{eq:nearest-root}.

\subsection{Condition on \texorpdfstring{$V$}{V}}

In this section, we show that $d_V(E_m)\ne0$
for any algebraic $V$, including $V=2.5$
in Fig.~3 of the main text.

For algebraic $V$, any solution of $d_V(E)=0$
in $I_V$ is algebraic.
Squaring both sides of
Eq.~\eqref{eq:arc-projection-inner-boundary}
twice gives
\begin{equation}
 [A(B+C)-BC]^2-4A^2BC=0,
\end{equation}
where $A=4-E^2$, $B=V^2-E^2$, and
$C=V^2-(E-1)^2$.
This is an eighth-degree polynomial in $E$
with algebraic coefficients, and hence all its
roots are algebraic.

On the other hand, $E_m$ is transcendental.
To see this, suppose that $E_m$ is algebraic.
By Eqs.~\eqref{eq:sm-betas-a}--\eqref{eq:sm-betas-b}, we have
\begin{equation}
 e^{2\pi i\beta_j(E_m)}
 =\frac{E_m-j}{V}
 +i\sqrt{1-\left(\frac{E_m-j}{V}\right)^2},
 \qquad j=0,1.
\end{equation}
Both quantities are algebraic, and so is their
product. However, the condition
$\beta_0(E_m)+\beta_1(E_m)\equiv m\alpha\pmod1$
gives
\begin{equation}
 e^{2\pi i[\beta_0(E_m)+\beta_1(E_m)]}
 =e^{2\pi i m\alpha}=(-1)^{2m\alpha}.
\end{equation}
Since $2m\alpha$ is algebraic and irrational
for any nonzero integer $m$, the right-hand side
is transcendental by the Gelfond--Schneider
theorem~\cite{sm-Gelfond1934}.
This contradiction shows that $E_m$ is
transcendental.

Therefore, $E_m$ cannot be a solution of
$d_V(E)=0$, which proves $d_V(E_m)\ne0$.

\section{Singular localization on sublattice \texorpdfstring{$A$}{A} in finite chains}
\label{sec:actual-K}
For fixed $m\ne0$ and $E_m\in I_V$, we now consider a periodic
eigenstate with $\delta=|E-E_m|\le L^{-1+o(1)}$.
We show that $D_{2,A}\to0$ for such eigenstates.
For the eigenstate at $E_{m,L}$ in Eq.~\eqref{eq:nearest-root},
we also show that the amplitudes return at Fibonacci separations.

\subsection{Effect of the energy difference on the amplitudes}
Let $f_m$ denote $f$ in Eq.~(14) of the main text with
$\beta_i=\beta_i(E_m)$ for $i=0,1$. Using $\beta_0+\beta_1\equiv m\alpha\pmod1$
and cancelling the common factors, we obtain
\begin{equation}
 \frac{f_m(x+\alpha)}{f_m(x)}
 =\frac{v(x+m\alpha)}{v(x)}
 =\left|\frac{E_m-V\cos(2\pi x)}
 {E_m-1-V\cos(2\pi x)}\right|
 =e^{h_{E_m}(x)}\not\equiv1.
 \label{eq:exact-profile}
\end{equation}
Since $\alpha$ is irrational, all poles of $f_m$
are simple.
Since the numerator and denominator of $f_m$
contain the same number of sine factors,
complete cancellation of all poles would make
$f_m$ constant, contradicting the above equation.
Thus at least one simple pole remains, and $f_m$
satisfies the conditions for Eq.~\eqref{eq:block-a}.

We consider $\theta$ such that $0<f_m(x_n)<\infty$,
$E_m\notin\{q_n,q_n+1\}$ and $q_i\ne q_j+1$ for all sites.
These conditions exclude only countably many $\theta$. Since the allowed values of $m$ are countable,
these conditions hold simultaneously for all
such $m$ for almost every $\theta$.
We now consider an actual eigenenergy $E$ of
the periodic chain and denote the corresponding
solution of Eq.~\eqref{eq:periodic} by $z(E)$.
Substituting Eq.~\eqref{eq:exact-profile} into
Eq.~\eqref{eq:h-actual-b} and using Eq.~\eqref{eq:h-actual-a},
we obtain
\begin{gather}
 \frac{|\psi^a_n|}{|\psi^a_1|}
 =\frac{f_m(x_n)}{f_m(x_1)}e^{\Delta_n}, \label{eq:perturbation-a}\\
 \Delta_n=\sum_{j=1}^{n-1}[h_E(x_j)-h_{E_m}(x_j)]-(n-1)\ln|z(E)|. \label{eq:perturbation-b}
\end{gather}
The last term describes the exponential envelope
imposed by PBC.
Since $E_m\in(-2,2)$, we have $|z(E_m)|=1$.
Moreover, $d\ln z/dE=\pm1/\sqrt{E^2-4}$
is bounded in a neighborhood of $E_m$.
Defining $\delta=|E-E_m|$, we have
\begin{equation}
 \begin{aligned}
 \bigl|\ln|z(E)|\bigr|
 &=\bigl|\ln|z(E)|-\ln|z(E_m)|\bigr|\\
 &\le C_m|E-E_m|=C_m\delta.
 \end{aligned}
 \label{eq:slope-bound}
\end{equation}

\subsection{Fractal dimension}
To determine the effect of $e^{\Delta_n}$ on
the fractal dimension, we first consider the
difference between $\Delta_n$ at neighboring sites.
By Eq.~\eqref{eq:perturbation-b}, we have
\begin{equation}
 \begin{aligned}
 \Delta_{n+1}-\Delta_n
 ={}&h_E(x_n)-h_{E_m}(x_n)-\ln|z(E)|\\
 ={}&\ln\left|1+\frac{E-E_m}{E_m-q_n}\right|\\
 &-\ln\left|1+\frac{E-E_m}{E_m-1-q_n}\right|\\
 &-\ln|z(E)|.
 \end{aligned}
 \label{eq:delta-difference}
\end{equation}
The last term is bounded by $C_m\delta$
according to Eq.~\eqref{eq:slope-bound}.
The first two terms depend on the distance
to the logarithmic singularities.
We therefore define
$t_n=\min\{|E_m-q_n|,|E_m-1-q_n|\}$
and consider the following two cases.

\textit{(i) $t_n<\max\{2\delta,L^{-1}\}$.}
Near the singularities, even a small energy
difference $\delta$ can lead to a large change
in $\Delta_n$.
Since both cosine factors have simple zeros,
$t_n<t$ implies that $x_n$ lies within a
distance $O(t)$ of a logarithmic singularity.
By Eq.~\eqref{eq:rotation-a}, we have
\begin{equation}
 \#\{n:t_n<t\}\le C_m(1+Lt).
 \label{eq:site-count}
\end{equation}
Here $\#\{n:t_n<t\}$ denotes the number of sites $n$ for which $t_n<t$.
Taking $t=\max\{2\delta,L^{-1}\}$, we find
that the number of such $n$ is at most
$C'_m(1+L\delta)$.

\textit{(ii) $t_n\ge\max\{2\delta,L^{-1}\}$.}
Since $\delta/t_n\le1/2$, using
$|\ln|1+x||\le2|x|$ for $|x|\le1/2$
in Eq.~\eqref{eq:delta-difference}, we obtain
$|\Delta_{n+1}-\Delta_n| \le\frac{4\delta}{t_n}+C_m\delta$.
For $j=0,1,\ldots$, Eq.~\eqref{eq:site-count} bounds the number of sites in
$2^j/L\le t_n<2^{j+1}/L$ by $C_m(1+2^{j+1})\le C'_m2^j$.
Since $1/t_n\le L/2^j$ on this interval, its contribution satisfies
\begin{equation}
 \sum_{2^j/L\le t_n<2^{j+1}/L}\frac1{t_n}
 \le C'_m2^j\frac{L}{2^j}=C'_mL.
\end{equation}
Since $t_n\ge L^{-1}$ and $t_n=O(1)$, there are only $O(\ln L)$
such intervals. Thus
\begin{equation}
 \begin{aligned}
 \sum_{n \text{ in } (ii)}|\Delta_{n+1}-\Delta_n|
 &\le4\delta\sum_{n \text{ in } (ii)}\frac1{t_n}+C_mL\delta\\
 &\le C'_mL\delta\ln L.
 \end{aligned}
 \label{eq:sm-log-variation}
\end{equation}

We divide the chain into blocks in two steps.

First, for each $n$ in case (i), we divide
the chain between sites $n$ and $n+1$.
The number of such divisions is at most
$C_m(1+L\delta)$.

Second, we start at the left end of each interval and add
sites one at a time. If including site $n+1$
would make the sum of $|\Delta_{n+1}-\Delta_n|$ exceed one,
we end the block at site $n$ and start a new one at site $n+1$.
Thus the sum within each block is at most one.

Since each $n$ is counted only once,
Eq.~\eqref{eq:sm-log-variation} bounds the number
of additional divisions by $C'_mL\delta\ln L$.
Including the divisions in case (i) and the initial block,
we obtain $J\le C_m(1+L\delta\ln L)$.
Within each block, $|\Delta_n-\Delta_{n'}|\le1$
for any two sites $n$ and $n'$.
By Eq.~\eqref{eq:block-a}, the sum of $f_m(x_n)^2$ in any block is
at most $B_m$ times its maximum, with the same $B_m$ for all blocks.
Since $e^{2\Delta_n}$ varies by at most a factor of $e^2$,
the corresponding bound for $|\psi^a_n|^2$ is $e^2B_m$ times its
maximum. Hence the participation number in each block satisfies
$K_b\le e^4B_m^2$. Combining the blocks as in Eq.~\eqref{eq:bridge-K},
we obtain
\begin{equation}
 K_{2,A}=\frac{(\sum_n|\psi^a_n|^2)^2}{\sum_n|\psi^a_n|^4}
 \le e^4B_m^2J\le C'_m(1+L\delta\ln L).
 \label{eq:fixed-m-bound}
\end{equation}
For $\delta\le L^{-1+o(1)}$, this gives $K_{2,A}=L^{o(1)}$
and hence $D_{2,A}=\ln K_{2,A}/\ln L\to0$.
In particular, Eq.~\eqref{eq:nearest-root} ensures that the eigenstate
at $E_{m,L}$ satisfies this condition. Thus $D_{2,A}\to0$ for the
nearest eigenstate shown in Fig.~3(b) of the main text.

\subsection{Amplitude returns at Fibonacci separations}
We consider the eigenstate at $E_{m,L}$, the eigenenergy closest to $E_m$.
For fixed $F_j$, Eq.~\eqref{eq:perturbation-b} gives
\begin{equation}
 \Delta_{1+F_j}=
 \sum_{n=1}^{F_j}\bigl[h_{E_{m,L}}(x_n)-h_{E_m}(x_n)\bigr]
 -F_j\ln|z(E_{m,L})|.
\end{equation}
By Eq.~\eqref{eq:nearest-root}, $E_{m,L}\to E_m$ as $L\to\infty$.
For each $1\le n\le F_j$, the choice of $\theta$ in Sec.~S8A
ensures that $E_m-q_n$ and $E_m-1-q_n$ are both nonzero.
The two logarithms in $h_{E_{m,L}}(x_n)$ therefore converge
to those in $h_{E_m}(x_n)$. Since $F_j$ is fixed, the sum tends to zero.
The last term also vanishes by Eq.~\eqref{eq:slope-bound},
since $F_j\bigl|\ln|z(E_{m,L})|\bigr|\le C_m F_j\delta_L\to0$.
Thus $\Delta_{1+F_j}\to0$, and Eq.~\eqref{eq:perturbation-a} gives

\begin{equation}
 \lim_{L\to\infty}\epsilon_j(L)
 =\lim_{L\to\infty}\left|\ln\frac{|\psi^a_{1+F_j}|}{|\psi^a_1|}\right|
 =\left|\ln\frac{f_m(x_{1+F_j})}{f_m(x_1)}\right| .
 \label{eq:actual-returns}
\end{equation}
For $m=-1$, the right-hand side gives the dashed line in
Fig.~3(d) of the main text. We next let $j\to\infty$.
For the golden mean, the Fibonacci numbers satisfy
$F_j\alpha-F_{j-1}=(-1)^{j-1}\alpha^j$~\cite[Eq.~(26.11.7)]{sm-NISTDLMF}.
Hence $x_{1+F_j}\to x_1\pmod1$. Continuity of $f_m$ at $x_1$ then gives
$\lim_{j\to\infty}\lim_{L\to\infty}\epsilon_j(L)=0$.

\subsection{Consecutive peaks for different \texorpdfstring{$m$}{m}}
\label{sec:peak-groups}
For the examples in Fig.~\ref{figS3},
$f_m$ has $|m|$ distinct simple poles,
\begin{equation}
 p_j=p_0+j\alpha\pmod1,\quad j=0,\ldots,|m|-1,\qquad
 p_0=\begin{cases}
 \beta_0-(m-1)\alpha,&m>0,\\
 \beta_1+\alpha,&m<0.
 \end{cases}
\end{equation}

Let $n_\ast$ be the site for which $x_{n_\ast}$
is closest to $p_0$ among $2\le n\le L-|m|$.
Since $x_{n_\ast+j}=x_{n_\ast}+j\alpha$,
Eq.~\eqref{eq:rotation-b} gives
$d(x_{n_\ast+j},p_j) =d(x_{n_\ast},p_0)=O(L^{-1})$.
Thus the $|m|$ consecutive sites $n_\ast,\ldots,n_\ast+|m|-1$ approach
their respective poles at the same distance.
Since these poles are simple, the amplitude
ratios between consecutive peaks approach
finite, nonzero values.

Since $\beta_0+\beta_1\equiv m\alpha\pmod1$,
we have $p_0-\alpha\equiv\pm\beta_1\pmod1$
and $p_{|m|-1}\equiv\mp\beta_0\pmod1$.
Using the above distance estimates and
Eqs.~\eqref{eq:sm-betas-a}--\eqref{eq:sm-betas-b}, we obtain
\begin{align}
 q_{n_\ast-1}
 &=V\cos(2\pi x_{n_\ast-1})\notag\\
 &=V\cos[2\pi(p_0-\alpha)]+O(L^{-1})\notag\\
 &=V\cos(2\pi\beta_1)+O(L^{-1})\notag\\
 &=E_m-1+O(L^{-1}), \label{eq:sm-peak-potential-a}\\[4pt]
 q_{n_\ast+|m|-1}
 &=V\cos(2\pi x_{n_\ast+|m|-1})\notag\\
 &=V\cos(2\pi p_{|m|-1})+O(L^{-1})\notag\\
 &=V\cos(2\pi\beta_0)+O(L^{-1})\notag\\
 &=E_m+O(L^{-1}). \label{eq:sm-peak-potential-b}
\end{align}
Substituting Eqs.~\eqref{eq:sm-peak-potential-a} and~\eqref{eq:sm-peak-potential-b}
into Eq.~\eqref{eq:reduce}, with $r_n(E)$ defined in Eq.~\eqref{eq:reduced-SM},
and using $|E_{m,L}-E_m|=\delta_L$ and $|z|\to1$,
we obtain
\begin{align}
 \frac{|\psi^a_{n_\ast-1}|}
 {|\psi^a_{n_\ast}|}
 &=O(\delta_L+L^{-1})\to0, \label{eq:sm-peak-drop-a}\\
 \frac{|\psi^a_{n_\ast+|m|}|}
 {|\psi^a_{n_\ast+|m|-1}|}
 &=O(\delta_L+L^{-1})\to0. \label{eq:sm-peak-drop-b}
\end{align}
Thus the amplitudes drop abruptly on both
sides of the $|m|$ consecutive peaks.
\begin{figure}[!ht]
 \centering
 \includegraphics[width=0.85\textwidth]{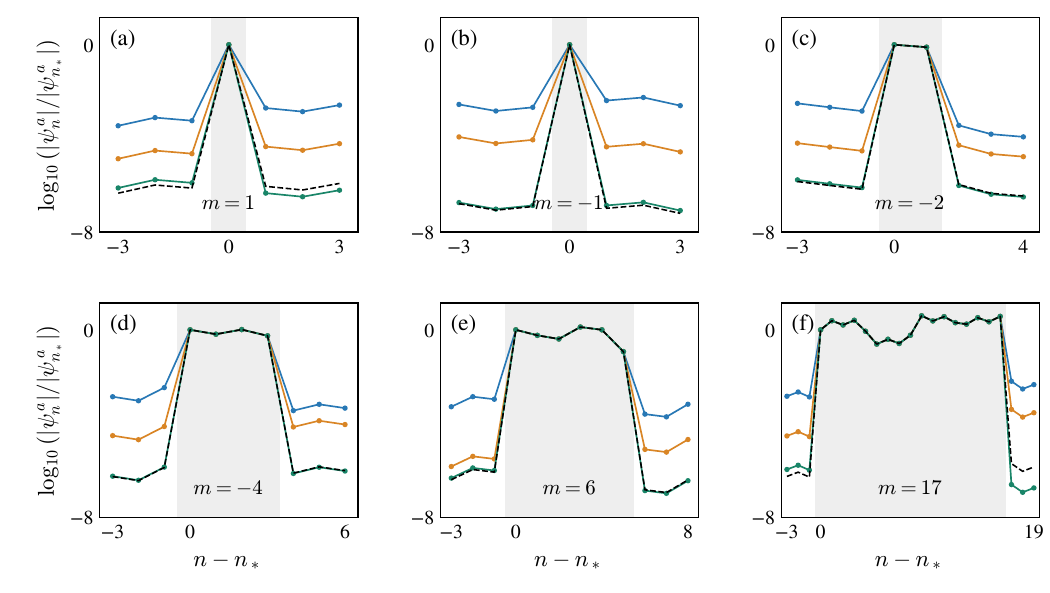}
 \caption{Spatial profiles of the eigenstates on sublattice $A$ at $E_{m,L}$, the eigenenergy closest to $E_m$, for (a) $m=1$, (b) $-1$, (c) $-2$, (d) $-4$, (e) $6$, and (f) $17$.
 Blue, orange, and green solid lines with circles show the numerical results for $L=2^{11}$, $2^{16}$, and $2^{22}$, respectively.
 The shaded region marks the $|m|$ consecutive peaks starting at $n_\ast$.
 All profiles are normalized to unity at $n_\ast$.
 Black dashed lines show the profile $f_m(x_n)$ at $E_m$ with the periodic correction for $L=2^{22}$.
 We take $V=2.5$ and $\theta=0.173$.}
 \label{figS3}
\end{figure}

\FloatBarrier

\makeatletter
\let\@FMN@list\@empty
\makeatother
\let\SMOriginalLabel\label
\renewcommand{\label}[1]{\SMOriginalLabel{SMbib-#1}}

\end{document}